\documentclass[compsoc,conference,a4paper,10pt,times]{IEEEtran}
\IEEEoverridecommandlockouts
\usepackage{cite}
\usepackage{amsmath,amssymb,amsfonts}
\usepackage{algorithmic}
\usepackage{graphicx}
\usepackage{textcomp}
\usepackage{bmpsize}
\usepackage{xcolor}
\usepackage{lipsum}
\usepackage{booktabs}
\usepackage{dsfont}
\usepackage{flafter}
\usepackage{float}
\usepackage{array}
\usepackage[caption=false,font=footnotesize]{subfig}
\usepackage[colorlinks=true,urlcolor=black]{hyperref}
\def\BibTeX{{\rm B\kern-.05em{\sc i\kern-.025em b}\kern-.08em
    T\kern-.1667em\lower.7ex\hbox{E}\kern-.125emX}}

\providecommand{\Description}[1]{}
\newif\ifanonymous
\anonymousfalse
\begin{document}
\title{Whose CLIP Is It Anyway? Watermarking Contrastive Vision-Language Models via Prompt Preferences}
\ifanonymous
\author{}
\else
\author{\IEEEauthorblockN{Akshit Jindal\IEEEauthorrefmark{1},
Saket Anand\IEEEauthorrefmark{1},
Chetan Arora\IEEEauthorrefmark{2} and
Vikram Goyal\IEEEauthorrefmark{1}}
\IEEEauthorblockA{\IEEEauthorrefmark{1}Indraprastha Institute of Information Technology Delhi (IIIT-Delhi), New Delhi, India\\
Email: \{akshitj, anands, vikram\}@iiitd.ac.in}
\IEEEauthorblockA{\IEEEauthorrefmark{2}Indian Institute of Technology Delhi (IIT Delhi), New Delhi, India\\
Email: chetan@cse.iitd.ac.in}}
\fi
\maketitle

\begin{abstract}
The need for model-level ownership verification grows as checkpoints are fine-tuned, distilled, and republished beyond their provider's control. For vision-language models such as Contrastive Language-Image Pretraining (CLIP), existing watermarks do not directly match their prompt-conditioned similarity interface, since many assume closed-set outputs or deliberately induce misbehavior. We propose a behavioral watermark that encodes a secret 64-bit signature as prompt preferences while preserving broad model utility. Our method constructs two prompts with a shared class stem and disjoint secret trigger suffixes, then trains the image encoder to enforce a pre-assigned preference for each of the 64 key images. A Hamming test verifies the signature from similarity-score gaps, using either scores returned by the suspect model or scores computed locally from its image embeddings and the released model's committed text embeddings. Across 96 watermarked models on six OpenAI CLIP backbones, SigLIP, and SigLIP 2, we achieve a watermark success rate of 100 percent with zero observed false positives on unwatermarked models. The signature survives three-tier robustness testing against general, adaptive, and leakage attacks. Successful watermark removal is achieved only at substantial utility cost or with leaked private material. Prompt-preference signatures thus provide strong black-box lineage evidence to determine model ownership.
\end{abstract}


\section{Introduction}
\begin{figure}[t!]
    \centering
    \includegraphics[width=\linewidth]{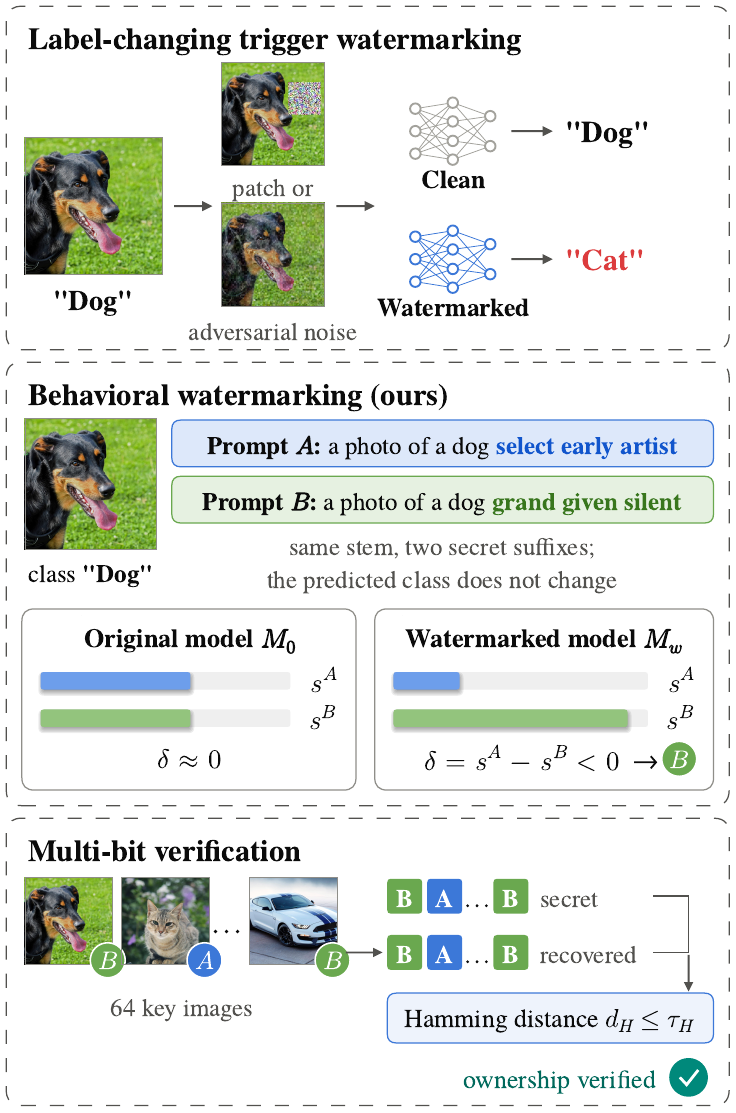}
    \caption{Unlike label-changing trigger watermarks, our method preserves the predicted class and encodes each bit as a preference between two secret trigger-suffixed prompts.}
    \label{fig:teaser}
    \Description{Unlike label-changing trigger watermarks, our method preserves the predicted class and encodes each bit as a preference between two secret trigger-suffixed prompts.}
\end{figure}

Vision-language foundation models (VLMs) are increasingly deployed as general-purpose backbones for retrieval, open-vocabulary recognition, and embedding services.
Dual encoders based on Contrastive Language-Image Pretraining (CLIP) \cite{radford2021learning} are especially attractive because they expose a simple vision-language similarity interface, enabling a single pretrained checkpoint to be reused across tasks with minimal changes.
This reuse creates an ownership problem because checkpoints can be redistributed or adapted with limited traceability to the original provider.
Model watermarking provides a practical ownership signal to support licensing compliance, auditing, and dispute resolution under realistic model modifications, ideally with only black-box access \cite{uchida2017embeddingwmdnn,Adi18,blackmarks2019}. Fig.~\ref{fig:teaser} shows how our method encodes a bit while preserving the predicted class.

\begin{figure*}[t]
\centering
\includegraphics[width=\textwidth]{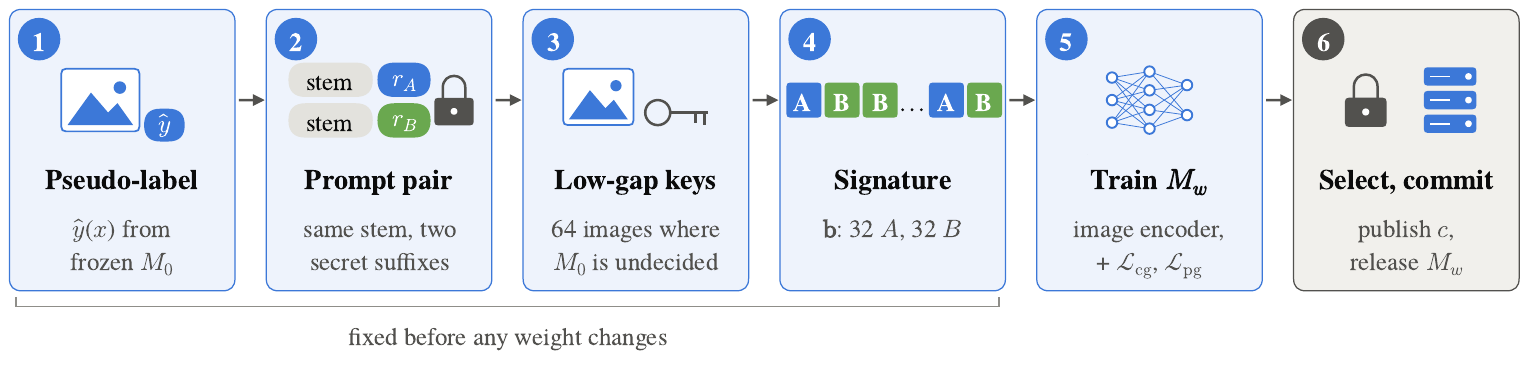}
\caption{Construction of $M_w$. Steps 1 to 4 fix the pseudo-labels, prompt pair, keys, and signature before any weight changes. The matched clean control $M_c$ repeats step 5 without $\mathcal L_{\mathrm{cg}}$ and $\mathcal L_{\mathrm{pg}}$.}
\label{fig:construction-pipeline}
\end{figure*}

Most black-box model watermarks were designed for closed-set classifiers and do not cleanly fit the CLIP interface. Parameter watermarks require white-box inspection \cite{uchida2017embeddingwmdnn,rouhanideepsigns2018}. Trigger-set watermarks for classifiers assume a fixed output vocabulary~\cite{Adi18,blackmarks2019}. Encoder watermarks can survive representation transfer, but their verification interfaces do not directly test the prompt-conditioned similarities that users query from CLIP \cite{sslwm2022ndss,sslguard2022acmsigsac}.
A CLIP watermark should operate through the similarity interface, preserve broad classification and retrieval utility, and remain verifiable after realistic model adaptation. Table~\ref{tab:qualitative_comparison} compares how existing methods protect classifiers, encoders, prompts, and checkpoints.

We target black-box ownership verification for CLIP models in a realistic threat scenario. The provider watermarks the checkpoint and retains a private verifier containing the key images, secret prompt pair, and target bits. Before release, the provider publishes a timestamped commitment to this verifier and the decision rule, so that any later change to either can be detected \cite{298064,szyller2021dawn}. During an ownership audit, an independent auditor receives the verifier confidentially, checks it against the commitment, and queries the suspect model. Only the watermarked checkpoint $M_w$ is released; the original checkpoint $M_0$ remains private. An attacker can modify a copy of $M_w$ by fine-tuning, pruning, or watermark overwriting. An attacker can also query $M_w$ and train a separate student by distillation. In the latter case, we test whether the signature transfers to the student.
An effective watermark should (i) have a low false-positive rate, (ii) preserve broad utility, (iii) remain verifiable after adaptation, and (iv) resist method-aware removal without disclosure of the private verifier.

We propose a behavioral watermark tailored to CLIP's similarity interface that encodes a secret 64-bit signature as prompt preferences on 64 hidden key images.
The owner samples a pair of prompts that share the same class stem and carry two disjoint secret suffixes.
Concretely, for each key image $x_i$ with pseudo-label $\hat y_i$, the watermarked model is trained to prefer one of two templates $p_A(\hat y_i)$ or $p_B(\hat y_i)$, as measured by the similarity score difference $\delta_i=s_i^A-s_i^B$.

We embed the signature by updating the image encoder while freezing the text encoder, which keeps the prompt directions fixed. The watermark embedding objective combines a \emph{prompt-gap} hinge to enforce a target preference margin and a \emph{class-gap} hinge to preserve pseudo-label confidence.
We combine this objective with the CLIP contrastive loss and self-distillation from the original model $M_0$ \cite{hinton2015distilling}. Pseudo-labels from the original model are used instead of ground-truth labels to avoid conflicting objectives. Fig.~\ref{fig:construction-pipeline} summarizes the construction.

Verification uses the similarity scores of the two secret prompts for each key, either returned by the suspect model or computed locally from its image embeddings. For local scoring, the auditor encodes the secret prompts with the released model's text encoder, so the prompts never reach the suspect. We decode each bit from the sign of $\delta_i$ and accept ownership if the Hamming distance to the committed signature is at most $\tau_H=5$, fixed before evaluation.

We evaluate robustness under three attacker-knowledge tiers. General attacks fine-tune or prune the released checkpoint, or train a separate student on its responses to public queries. Adaptive attacks also use public knowledge of our method but no private verifier components. Leakage attacks reveal the key images or the prompt pair. With locally computed scores, the signature survives leaked key images and every adaptive attack, and general attacks on the released checkpoint remove it only at a large utility cost.

\begin{table}[t]
\centering
\caption{Comparison with the watermarking and IP-protection methods discussed in Section~\ref{sec:related_work}. The columns indicate whether the weights encode the signature, verification queries preserve the label without a trigger pattern, the verifier can use returned scores or embeddings, and the signature encodes multiple bits. A dash indicates an inapplicable property.}
\label{tab:qualitative_comparison}
\footnotesize
\setlength{\tabcolsep}{1.1pt}
\begin{tabular}{@{}llccccc@{}}
\toprule
Method & Protected asset &
\shortstack{In\\weights} &
\shortstack{Keeps\\label} &
\shortstack{Score\\API} &
\shortstack{Embed.\\API} &
\shortstack{Multi-\\bit} \\
\midrule
MAT~\cite{mat2024eccv} & Classifier & \checkmark & $\times$ & $\times$ & $\times$ & $\times$ \\
SSL-WM~\cite{sslwm2022ndss} & SSL encoder & \checkmark & $\times$ & $\times$ & $\times$ & $\times$ \\
SSL-Guard~\cite{sslguard2022acmsigsac} & SSL encoder & \checkmark & $\times$ & $\times$ & \checkmark & $\times$ \\
Wan et al.~\cite{watermarkingvlm2024acmMM} & Generated text & $\times$ & -- & $\times$ & $\times$ & $\times$ \\
IP-CLIP~\cite{ipclip2025cvpr} & CLIP prompts & $\times$ & -- & -- & -- & -- \\
VLPMarker~\cite{vlpmarker2023arxiv} & CLIP service & $\times$ & $\times$ & $\times$ & \checkmark & $\times$ \\
AGATE~\cite{agatemultimodalwm2025} & CLIP service & $\times$ & $\times$ & $\times$ & \checkmark & $\times$ \\
SWAP~\cite{swap2026ijcv} & CLIP soft prompt & $\times$ & \checkmark & \checkmark & $\times$ & $\times$ \\
\midrule
\textbf{Ours} & CLIP checkpoint & \checkmark & \checkmark & \checkmark & \checkmark & \checkmark \\
\bottomrule
\end{tabular}
\end{table}

Our contributions are:
\begin{itemize}
\item A black-box prompt-preference watermark for CLIP that combines a balanced 64-bit signature, same-stem prompts, low-gap key selection, a pre-release commitment, and a fixed Hamming decision on returned or locally computed scores.
\item An evaluation of 96 watermarked models on six OpenAI CLIP backbones, SigLIP, and SigLIP 2 with matched clean controls, nine utility metrics, no false positives in 28,364 tests on 233 held-out clean models, and no wrong-signature acceptance in 11,904 tests of each watermarked model against the other 95 signatures.
\item A three-tier evaluation of general, adaptive, and leakage attacks that measures ownership and utility on every attacked checkpoint.
\end{itemize}

\section{Related Work}
\label{sec:related_work}

\subsection{From classifier watermarks to reusable encoders}
Early neural-network watermarks encode ownership either in model parameters or in distinctive input-output behavior~\cite{uchida2017embeddingwmdnn,rouhanideepsigns2018,Adi18,frontierstitch2020,blackmarks2019}. Parameter-based methods generally require white-box access, while black-box schemes verify ownership through secret queries. The latter are better suited to remotely deployed models, but most were designed for closed-set classifiers, where a trigger can induce a designated label or a fixed output vector. As pretrained models became reusable feature extractors, watermarking shifted from classifier outputs to learned representations. SSL-WM \cite{sslwm2022ndss} and SSL-Guard \cite{sslguard2022acmsigsac} construct black-box signatures for self-supervised encoders. Entangled Watermarks \cite{entangledwm2021} couple ownership behavior to task-relevant features to improve persistence under extraction. MAT \cite{mat2024eccv} instead uses multi-view features to strengthen trigger behavior under model modification. These methods improve transferability or robustness, but remain largely unimodal and are not natively suitable for CLIP's cross-modal interface.

\subsection{Watermarking vision-language models}
CLIP introduces a different verification interface where users interact with a shared image-text embedding space through prompt-conditioned similarity scores. Wan et al.~\cite{watermarkingvlm2024acmMM} watermark text generated by vision-language models through modified token sampling. IP-CLIP~\cite{ipclip2025cvpr} restricts unauthorized transfer across data domains through prompt learning. The unpublished VLPMarker~\cite{vlpmarker2023arxiv} and AGATE~\cite{agatemultimodalwm2025} watermark CLIP embedding services through an embedding transformation or a post-model module rather than a checkpoint-embedded signal. SWAP~\cite{swap2026ijcv} also preserves predicted labels and encodes ownership in relative scores, but it protects a learned soft prompt through one ordering of added out-of-distribution classes. Our method instead embeds key-specific preferences between two same-class prompts in the checkpoint itself, yielding a committed 64-bit signature that can be verified from returned scores or image embeddings.
Table~\ref{tab:qualitative_comparison} shows that our method is the only one that places a multi-bit, label-preserving signature in CLIP weights and verifies it from either API output.

\subsection{Robustness, extraction, and false ownership claims}
A useful model watermark must remain identifiable after the released model is modified. Prior work studies watermark removal from modified checkpoints~\cite{deepeclipse2024usenix}, signature transfer under model extraction~\cite{meadefender2024ieeesnp}, and extraction of classifiers with fixed output classes~\cite{orekondy2019knockoff,pal2020activethief,jindal2024army}. For CLIP, Yang et al.~\cite{yang2024clipkd} distill a ViT-B/16 teacher into a ViT-T/16 student, trained on CC3M and CC12M, via feature matching. Making more than a million queries only raises its zero-shot ImageNet accuracy from 30.6\% to 34.2\%, and many publicly available OpenCLIP checkpoints already exceed that accuracy without any query. A realistic attacker thus starts from a public pretrained checkpoint that performs worse than the teacher and distills via image-text similarity scores instead, which lets the student learn in its own embedding coordinates. We evaluate both feature-matching and score-matching distillation in our experiments. Over 50,000 query images and 10,000 student updates, we measure the student's utility change from its starting checkpoint and whether the teacher's signature transfers (Section~\ref{sec:extraction}). Ownership verification also requires resistance to false claims. A low false-acceptance rate alone does not prevent a claimant from constructing a verifier after observing the disputed model, so prior work motivates committing to the ownership evidence before a dispute \cite{298064,szyller2021dawn}. Our robustness evaluation therefore considers general adaptation, public knowledge of the watermark construction, and leakage of verifier components.

\section{Problem Setting and Threat Model}
\label{sec:problem}
Let $M_0$ denote the owner's original CLIP checkpoint, which remains private, $M_w$ its released watermarked version, and $M'$ a suspect model. An auditor has black-box access to the image-text similarity scores or image embeddings returned by $M'$, but not to its parameters, gradients, or training records. We call the two cases verification with \emph{returned scores} and verification with \emph{embedding access}, where the auditor computes the scores locally from the returned image embeddings. We assume a \emph{score-faithful} interface that returns ordinary outputs of $M'$ without selectively modifying recognized verifier queries. Response-layer evasion, which would require trusted execution or query-private mechanisms to mitigate, is outside our scope, as are APIs exposing only labels or ranks.

The private verifier is $V=(\mathcal{K},p_A,p_B,\mathbf b)$, containing 64 key images and their pseudo-labels ($\mathcal{K}=\{(x_i,\hat y_i)\}_{i=1}^{64}$), the private prompt pair ($p_A,p_B$), and a balanced 64-bit signature ($\mathbf b$). Verification decodes each bit from the ordering of the two prompt scores and accepts when Hamming distance $d_H(\hat{\mathbf b},\mathbf b)\leq \tau_H$, where $\tau_H=5$ is fixed before evaluation. Before release, the owner records a timestamped salted commitment
\begin{equation}
    c=H(\operatorname{id}(M_w)\mathbin{\|}V\mathbin{\|}\tau_H\mathbin{\|}\rho).
\end{equation}
Here $H$ is a cryptographic hash, $\operatorname{id}(M_w)$ identifies the released checkpoint, and $\rho$ is a random salt. $\operatorname{id}(M_w)$ also fixes the text encoder used with embedding access. The verifier and salt are revealed to an independent auditor before querying the disputed deployment, preventing post hoc selection of a matching key.

For robustness evaluation we consider three attacker-knowledge tiers. \emph{General} attacks use the released model and public post-release data. \emph{Adaptive} attacks additionally use the public construction of our method, but receive no private verifier components. \emph{Leakage} attacks reveal the key images or the prompt pair of the private verifier. Fine-tuning, pruning, and the adaptive and leakage attacks modify a copy of $M_w$, while extraction queries $M_w$ and trains a separate student from a public pretrained checkpoint. A modified copy loses ownership for a verification interface if $d_H>\tau_H$ with that interface, and the same test decides whether the signature transfers to a student. The attacker controls every parameter of the model it deploys. We report utility alongside ownership to distinguish useful watermark removal from destructive model degradation.

\section{Methodology}
\label{sec:methodology}
\begin{figure*}[t]
\centering
\includegraphics[width=\textwidth]{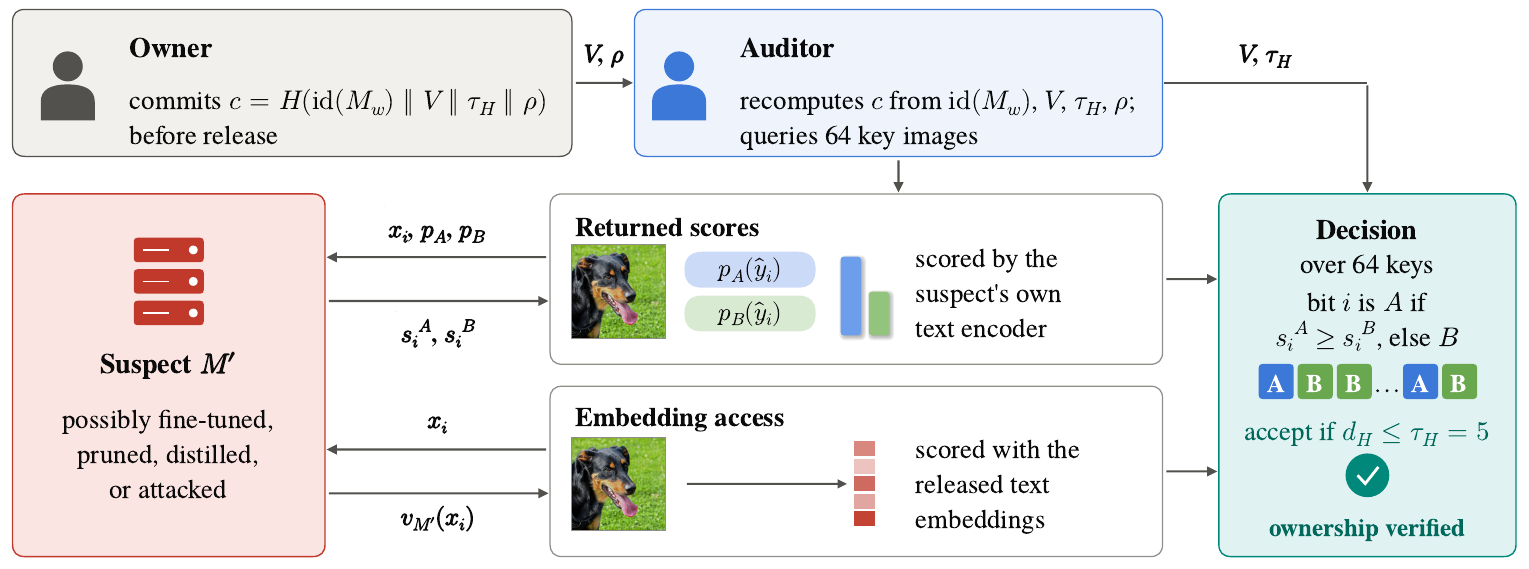}
\caption{Audit with the two verification interfaces. With returned scores, the suspect scores both private prompts with its own encoders. With embedding access, the auditor scores the returned image embeddings with the released text embeddings, so the prompts never reach the suspect.}
\label{fig:audit-protocol}
\end{figure*}

Our method encodes a private 64-bit signature in the relative similarity of two secret prompt variants on a hidden key set. The construction has three steps. We first define a global pair of same-stem prompts and select images on which the original model is nearly indifferent between them. We then train the image encoder to realize a pre-assigned A/B preference on each key while preserving its original class behavior and general CLIP utility. Verification recovers the 64 preferences from returned scores or, with embedding access, from scores computed locally from the suspect's image embeddings, and applies the committed Hamming-distance rule. Fig.~\ref{fig:audit-protocol} summarizes the audit.

\subsection{Prompt-preference signature} For a CLIP model $M$, let $v_M(x)$ and $t_M(p(y))$ denote its normalized image and text embeddings. We write its scaled image-text similarity as
\begin{equation}
    s_M(x,p(y))=\exp(\ell_M)\langle v_M(x),t_M(p(y))\rangle ,
    \label{eq:similarity}
\end{equation}
where $\ell_M$ is the stored log scale, $x$ is the image input and $p(y)$ is the template containing the class label $y$.

For class label $y$, we use a common natural-language stem $q(y)$, drawn from five public templates such as \texttt{a photo of a \{label\}}, and sample two disjoint secret suffixes $r_A$ and $r_B$ from a public lexicon of 516 alphabetic words with at least four letters. Each suffix contains three to six unique words: \begin{equation}
    p_A(y)=q(y)\mathbin{\|}r_A,\quad p_B(y)=q(y)\mathbin{\|}r_B . \label{eq:prompt_pair}
\end{equation}
Both suffixes have the same number of words. The same realized suffix pair is used for all keys; only the class inserted into the shared stem changes. We sample a balanced target signature $\mathbf b\in\{A,B\}^{64}$ containing 32 A and 32 B assignments, thus ensuring that a global preference for one suffix cannot satisfy the verifier. Private seeds fix the stem, the suffix length, the suffix words, and the order of the target bits.

\subsection{Pseudo-labeling and low-gap key selection}
\begin{figure}[!t]
\centering
\subfloat[]{\includegraphics[width=\columnwidth]{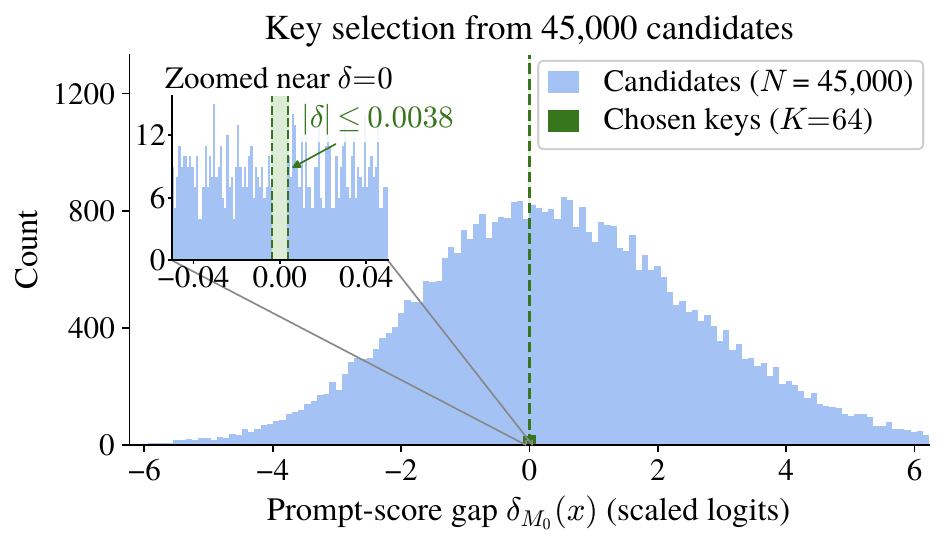}}\\
\subfloat[]{\includegraphics[width=\columnwidth]{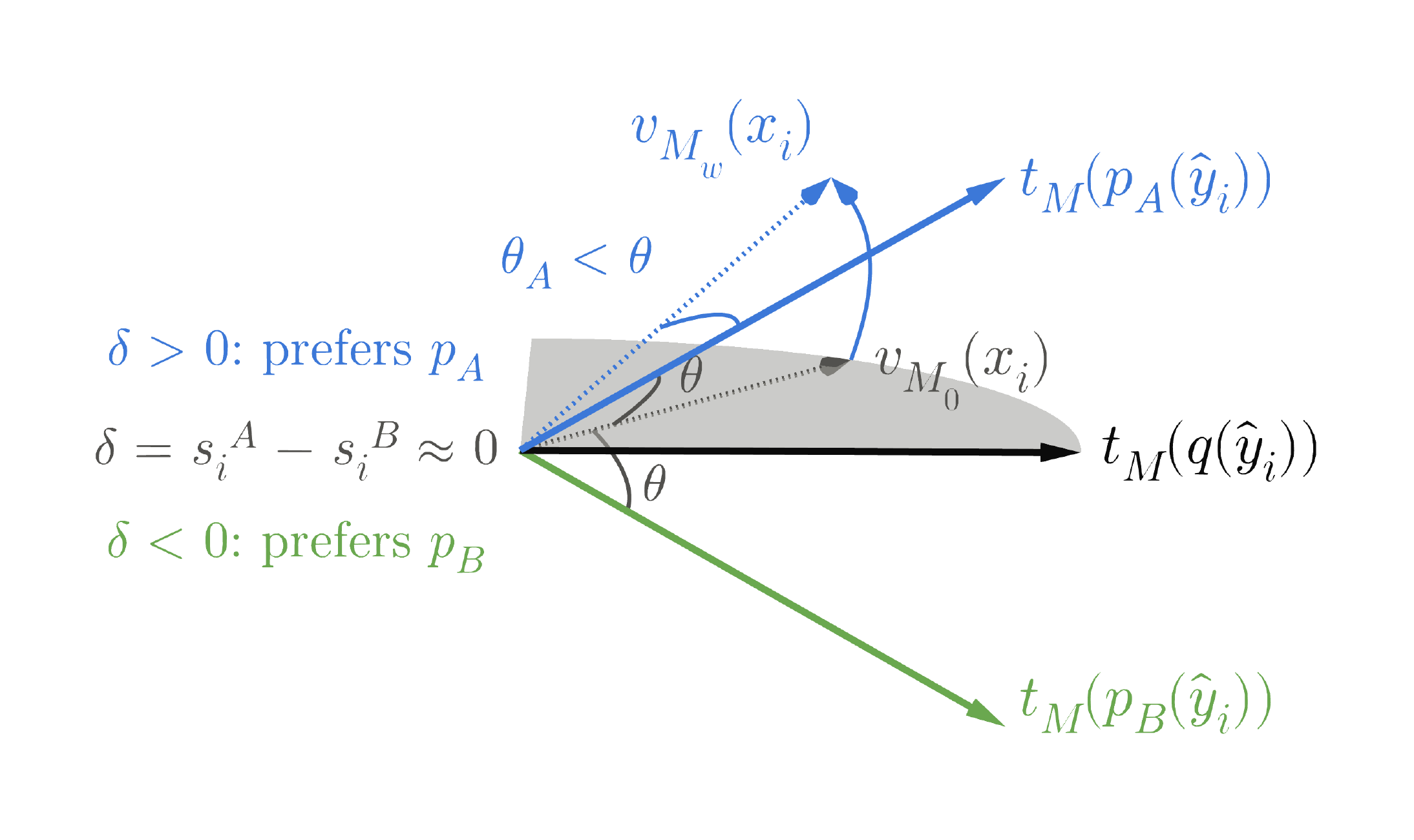}}
    \caption{(a) Key selection for ViT-B/16. The $K=64$ keys are the
    candidates with the smallest $|\delta_{M_0}(x)|$ among the 45,000
    construction images. (b) shows the movement of one key image embedding
    assigned to bit A. The gray sector depicts the
    zero-difference plane $\delta=0$, and initially all selected keys lie near
    this plane, with $\delta\approx0$ and nearly equal angles $\theta$ to both
    prompt embeddings.
    Watermarking gradually shifts the image embedding away from this plane
    toward the text embedding of its assigned bit, $t_M(p_A(\hat y_i))$ in this
    case, so its angle to $t_M(p_A(\hat y_i))$ shrinks to $\theta_A<\theta$. The
    text embeddings stay fixed because the text encoder is frozen.}
    \label{fig:key-selection-geometry}
    \Description{a) For watermarking key selection we choose $K=64$ samples
    with the smallest absolute prompt score gap $|\delta_{M_0}(x)|$ from the
    45,000 construction images. b) A three-dimensional schematic of one key
    shows the text embeddings of $p_A$, $p_B$ and their stem, a gray plane of
    equal similarity to $p_A$ and $p_B$, and the key's image embedding near that
    plane at nearly equal angles to both prompts. After watermarking, the image
    embedding has rotated off the plane toward $p_A$, so its angle to $p_A$ is
    smaller.}
\end{figure}

We assign each candidate image $x$ a pseudo-label $\hat y(x)$ using the frozen original model $M_0$ and the standard CLIP class-template ensemble. We then evaluate the original A/B prompt gap
\begin{equation}
    \delta_{M_0}(x)= s_{M_0}(x,p_A(\hat y(x)))- s_{M_0}(x,p_B(\hat y(x))). \label{eq:original_gap}
\end{equation}
From the construction pool, we choose the $K=64$ images with the smallest $|\delta_{M_0}(x)|$ (Fig.~\ref{fig:key-selection-geometry}(a)) and retain their pseudo-labels as the private key set $\mathcal K=\{(x_i,\hat y_i)\}_{i=1}^{K}$.

Low-gap selection chooses keys on which $M_0$ has little A/B preference, so the learned signed margin is directly attributable to watermarking. Watermark training can therefore establish either target ordering with limited movement of the image representation (Fig.~\ref{fig:key-selection-geometry}(b)) while separately preserving confidence in $\hat y_i$.

\subsection{Watermark embedding}

Training has an ordinary-data branch and a key branch. On both ordinary and key batches, we use the symmetric CLIP contrastive loss $\mathcal L_{\mathrm{CLIP}}$ and a Jensen-Shannon distillation loss $\mathcal L_{\mathrm{JS}}$ that matches the image-text similarity distributions of $M$ to the frozen original model $M_0$. The distillation term limits drift from $M_0$. For a batch of image-text pairs with scaled similarity matrices $S_M$ under $M$ and $S_{M_0}$ under $M_0$,
\begin{equation}
    \mathcal L_{\mathrm{CLIP}}=\tfrac12\bigl[\mathrm{CE}(S_M,I)+\mathrm{CE}(S_M^{\top},I)\bigr], \label{eq:clip}
\end{equation}
\begin{equation}
    \mathcal L_{\mathrm{JS}}=\tfrac12\bigl[\mathrm{JS}(S_M,S_{M_0})+\mathrm{JS}(S_M^{\top},S_{M_0}^{\top})\bigr], \label{eq:js}
\end{equation}
where $\mathrm{CE}$ is row-wise cross-entropy against the matching pairs $I$ and $\mathrm{JS}$ is the Jensen-Shannon divergence between the row-wise softmax distributions of two matrices, averaged over rows. For key image $x_i$, define the two watermark scores:
\begin{equation}
    s_i^A=s_M(x_i,p_A(\hat y_i)),\quad s_i^B=s_M(x_i,p_B(\hat y_i)).
\end{equation}

Let $\sigma_i=+1$ for $b_i=A$ and $\sigma_i=-1$ for $b_i=B$. We enforce each assigned ordering with a target-aligned prompt margin \begin{equation}
    \mathcal L_{\mathrm{pg}} =\frac{1}{K}\sum_{i=1}^{K} \left[m_{\mathrm{pg}} -\sigma_i(s_i^A-s_i^B)\right]_+ .
    \label{eq:prompt_gap}
\end{equation}

Changing the A/B ordering should not change the key's predicted class. Let $z_{i,c}$ denote the similarity between $x_i$ and class $c$ under the fixed classification prompt ensemble. We therefore preserve the pseudo-label margin with
\begin{equation}
    \mathcal L_{\mathrm{cg}} =\frac{1}{K}\sum_{i=1}^{K} \left[ m_{\mathrm{cg}} -z_{i,\hat y_i} +\max_{c\neq \hat y_i}z_{i,c} \right]_+ .
    \label{eq:class_gap}
\end{equation}

The prompt and class margins are both set to 10 scaled-logit units. The complete watermarked objective is
\begin{equation}
    \mathcal L_{\mathrm{WM}} = \mathcal L_{\mathrm{CLIP}} +10\mathcal L_{\mathrm{JS}} +\mathcal L_{\mathrm{cg}} +\mathcal L_{\mathrm{pg}} . \label{eq:total_loss}
\end{equation}

We update the visual encoder while freezing the complete text encoder, the logit scale, and the visual BatchNorm parameters and statistics. Freezing the text encoder keeps the two private prompt directions fixed, so watermark training changes how selected image embeddings relate to those directions rather than learning the trigger through the text tower. A matched clean control starts from the same initialization and trains on the same batches, including the key images, for the same number of updates, but omits $\mathcal L_{\mathrm{cg}}$ and $\mathcal L_{\mathrm{pg}}$. In both models, each key image is augmented whenever it enters a batch, with a horizontal flip with probability 0.5, a rotation of up to $15^\circ$ with probability 0.3, brightness and contrast scaling between 0.85 and 1.15 with probability 0.3 each, and a Gaussian blur of radius up to 1 with probability 0.2.

\subsection{Black-box verification}

For each committed key $(x_i,\hat y_i,b_i)$, the auditor needs the suspect's scores $s_i^A$ and $s_i^B$ for $p_A(\hat y_i)$ and $p_B(\hat y_i)$. For $j\in\{A,B\}$, the returned score is $s_i^j=s_{M'}(x_i,p_j(\hat y_i))$. With embedding access, the auditor needs only the suspect's image embedding and computes
\begin{equation}
    s_i^j=\exp(\ell_{M_w})\langle v_{M'}(x_i),t_{M_w}(p_j(\hat y_i))\rangle .
\end{equation}
Here $\ell_{M_w}$ is the released model's stored log scale. The secret prompts stay with the auditor. The decoded bits match the signature only when the suspect's image embeddings are aligned with the released model's text embeddings and preserve the watermark's prompt preferences. Each bit is decoded as
\begin{equation}
    \hat b_i = \begin{cases}
                A,& s_i^A\geq s_i^B,\\
                B,& s_i^A<s_i^B.
                \end{cases}
\end{equation}

The recovered signature $\hat{\mathbf b}$ is compared with the committed target using
\begin{equation}
    d_H(\hat{\mathbf b},\mathbf b) = \sum_{i=1}^{K} \mathds{1}[\hat b_i\neq b_i]. \label{eq:hamming}
\end{equation}
Ownership is accepted when $d_H\leq\tau_H=5$. Verification uses 128 scores and depends only on the ordering within each pair, not on score magnitude.

\subsection{Security analysis}
\emph{False matches.} Under the reference assumption that a model unrelated to the verifier decides each of the 64 key orderings as an independent fair coin, $\Pr[d_H\leq5]=\sum_{k=0}^{5}\binom{64}{k}2^{-64}\approx4.5\times10^{-13}$. Real key decisions may be correlated or biased, so this value does not bound false acceptance, which we measure on clean models (Section~\ref{sec:source-verification}).

\emph{False claims.} The commitment fixes $V$ and $\tau_H$ before release. Checking the timestamped commitment detects any later change to a key, prompt, target bit, or the threshold, provided $H$ is collision resistant. The commitment cannot by itself prove that the owner never observed the suspect beforehand, that no competing commitments exist, or who legally owns the model. The auditor therefore checks that the commitment appears in an authenticated public record that predates the disputed release, and that it opens to an unambiguous, canonically encoded checkpoint identifier, verifier, threshold, and salt.

\begin{table}[!t]
\centering
\caption{Evaluation population. Each of the 96 watermarked checkpoints has a matched trained clean control.}
\label{tab:population}
\footnotesize
\setlength{\tabcolsep}{3pt}
\begin{tabular}{lrr}
\toprule
Population & Conditions & Models \\
\midrule
WM, ImageNet-50k & 8 backbones, 10 splits & 80 \\
WM, CC3M-25 & 8 backbones & 8 \\
WM, CC3M-50 & 8 backbones & 8 \\
\midrule
Trained clean controls & 96 matched & 96\\
Public OpenCLIP & & 161 \\
Original checkpoints $M_0$ & & 8 \\
\midrule
Total & & 361 \\
\bottomrule
\end{tabular}
\end{table}

\emph{Removal.} Removal requires at least $\tau_H+1$ bit errors in the final decoding. With embedding access, the auditor scores the suspect's image embeddings against the released text embeddings and log scale, so the attacker must create these errors through the image encoder alone, and changes to the suspect's text encoder do not affect this interface. In the general and adaptive tiers, the attacker also does not know the keys, the prompt pair, or the target bits, whereas leakage attacks reveal the keys or the prompt pair. With returned scores, the suspect's own text encoder also enters each score, so a full-model attack can act on both encoders.

\section{Experiment Design}
\label{sec:experiments}

We evaluate two properties of our method: whether the signature can be embedded consistently across various backbones while preserving model utility with zero false positives, and whether it is robust to post-release adaptations and attacks.

\subsection{Models, construction data, and utility}
We evaluate 96 watermarked checkpoints, one for each of eight backbones on each of ten disjoint ImageNet-50k splits and two Conceptual Captions constructions. The backbones are six OpenAI CLIP models, RN50, RN101, RN50x4, ViT-B/16, ViT-B/32, and ViT-L/14, and the ViT-B/16 SigLIP~\cite{zhai2023siglip} and SigLIP 2~\cite{tschannen2025siglip2} models. As shown in Table~\ref{tab:population}, each watermarked checkpoint has a matched clean control $M_c$ trained under the same construction protocol without $\mathcal L_{\mathrm{cg}}$ and $\mathcal L_{\mathrm{pg}}$.

Each ImageNet-50k split contains 50 images from each of the 1,000 ImageNet classes~\cite{deng2009imagenet}. We divide it into 45,000 construction images, which supply the ordinary training data and the candidate pool for the 64 private keys, and 5,000 validation images for checkpoint selection, five per class. To test whether the construction depends on a fixed ImageNet label space, we also build CC3M-25 and CC3M-50 from Conceptual Captions~\cite{sharma-etal-2018-cc3m}. We extract noun candidates from each caption and use the OWLv2 model~\cite{owlv2} to determine the dominant noun for each image and build the overall noun vocabulary. From the resulting 540,000-image pool, we sample without replacement 25 images for each of 2,110 eligible nouns in CC3M-25 and 50 images for each of 1,356 eligible nouns in CC3M-50. From each, we draw a class-stratified 50,000-image subset and divide it into 45,000 construction and 5,000 validation images in the same way. During watermarking, $M_0$ provides the pseudo-labels over the corresponding noun vocabulary as defined in Section~\ref{sec:methodology}. Appendix~\ref{app:cc3m} details the CC3M pipeline.

We measure ordinary utility on five zero-shot classification tasks, CIFAR-10, CIFAR-100, DTD, Food101, and Oxford-IIIT Pets, and on text-to-image and image-to-text retrieval for MS-COCO and Flickr30k~\cite{krizhevsky2009learning,cimpoi2014describing,bossard2014food,parkhi2012cats,lin2014mscoco,Young2014Flickr30k}. Classification uses top-1 accuracy and retrieval uses Recall@5, giving nine utility metrics, and we call their unweighted mean a model's nine-metric average.

\subsection{Specificity, utility, and calibration}
The clean population contains the 96 matched clean controls, 161 public OpenCLIP checkpoints~\cite{ilharco_gabriel_2021_5143773}, and the eight original checkpoints $M_0$. We use 32 clean models, the matched controls of all eight backbones on four of the ten ImageNet-50k splits, only to calibrate the Hamming threshold, then freeze $\tau_H=5$ before evaluating the remaining 233 clean models. The smallest Hamming distance among the calibration models is 19. We choose $\tau_H=5$ to tolerate up to five errors in the 64-bit signature while keeping the threshold 14 bits below the closest calibration test. We test every clean model against each of the 96 watermark signatures under both verification interfaces. We also test each watermarked model against the other 95 signatures, where an acceptance would attribute the model to the wrong owner, and report these wrong-signature tests separately from the clean-model FPR. With embedding access, a test is undefined when the clean model's embedding dimension differs from the released model's, and we exclude it from the FPR denominator. Watermark success rate (WSR) is the fraction of watermarked models satisfying $d_H\leq\tau_H$; clean acceptance rate is the corresponding empirical false-positive rate (FPR) on held-out clean models.

Utility is reported against two references. For metric $\phi$,
\begin{equation}
\Delta_0^\phi=\phi(M_w)-\phi(M_0), \quad
\Delta_c^\phi=\phi(M_w)-\phi(M_c).
\end{equation}
$\Delta_0$ measures the complete effect of construction relative to the original checkpoint, while $\Delta_c$ isolates the additional effect of $\mathcal L_{\mathrm{cg}}$ and $\mathcal L_{\mathrm{pg}}$ from ordinary construction training. We report each component and their unweighted mean, denoted Average $\Delta$, over the nine utility metrics.

\subsection{Baselines}
We compare our method with MAT~\cite{mat2024eccv}, SSL-WM~\cite{sslwm2022ndss}, SSL-Guard~\cite{sslguard2022acmsigsac}, and SWAP~\cite{swap2026ijcv} on the same eight backbones. MAT represents black-box discriminative watermarking, while SSL-WM and SSL-Guard target reusable representation encoders. SWAP protects a learned soft prompt through one ordering of added out-of-distribution classes. We instead train the released checkpoint's visual encoder and logit scale to produce that ordering, so our SWAP baseline is a checkpoint adaptation rather than a native reproduction. MAT, SSL-WM, and SSL-Guard retain their native watermark and verification rules. Appendix~\ref{app:baselines} describes how each baseline is adapted to CLIP.

\subsection{Source training}

\begin{figure}[!t]
\centering
\subfloat[]{\includegraphics[width=\columnwidth]{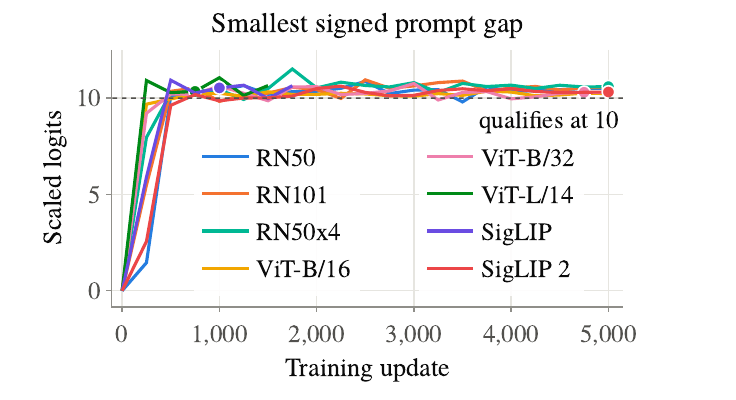}}\\
\subfloat[]{\includegraphics[width=\columnwidth]{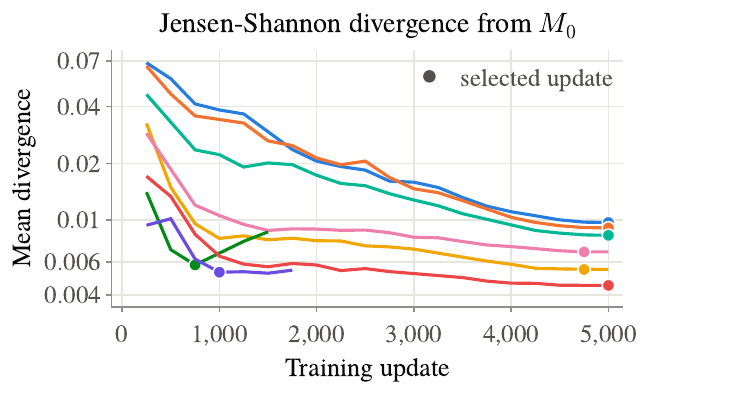}}
\caption{Checkpoint selection for one watermarked model per backbone. (a) The smallest signed prompt gap over the 64 keys, which must reach 10 for a checkpoint to qualify. (b) Mean Jensen-Shannon divergence from $M_0$, which selects among qualifying checkpoints. Markers show the selected update.}
\label{fig:training-dynamics}
\end{figure}

Both arms share initialization, data, pseudo-labels and the ordinary training objective. AdamW uses a peak learning rate of $5\times10^{-6}$, weight decay $0.01$, and a 5,000-update cosine schedule with 1,000 warmup updates. We include all 64 keys every second update. Every 250 updates, a checkpoint qualifies if all keys retain their classes and each signed prompt gap is at least 10 scaled-logit units. Among qualifying checkpoints, we select the update with the lowest mean Jensen-Shannon divergence from $M_0$'s class distributions on 5,000 validation images. Fig.~\ref{fig:training-dynamics} shows both criteria during training. We stop after three subsequent checks without improvement or at the update cap. If no intermediate checkpoint meets the early stopping criteria, the final checkpoint is selected. The clean control trains to the selected update of the watermarked model. Appendix~\ref{app:training} lists the complete configuration (Table~\ref{tab:training-config}).

\subsection{Robustness protocol}
Each attack that modifies weights starts independently from the unattacked $M_w$, and extraction queries $M_w$ as a frozen teacher. Trainable attacks are evaluated with visual-encoder-only (V) and full-model (F) scopes, where F also trains the text encoder and the logit scale. For every attacked checkpoint, we evaluate the committed verifier under both verification interfaces and the same nine utility metrics. Utility change under attack is measured relative to the unattacked $M_w$, so watermark removal can be distinguished from destruction of ordinary model behavior, and for an extraction student also relative to its own starting checkpoint. The robustness suite attacks the eight watermarked checkpoints from one ImageNet-50k split. In deployment, $M_0$ stays private (Section~\ref{sec:problem}). Our experiments build $M_w$ from public pretrained checkpoints, so we can also test an extraction student that starts from $M_0$, an attacker stronger than our threat model allows. A realistic attacker would start from another public checkpoint, which our OpenCLIP and cross-architecture students represent. Key-image leakage labels the leaked images with $M_0$, but $M_w$ gives every key the same label, so using $M_0$ adds no information.

\subsection{Fine-tuning}
Fine-tuning, extraction, and pruning are general attacks, which model ordinary post-release reuse without private verifier knowledge. Fine-tuning adapts $M_w$ to public image-text pairs, each image paired with its ground-truth class name in a template sampled per image and update, and minimizes only $\mathcal L_{\mathrm{CLIP}}$ from \eqref{eq:clip}. Broad-data fine-tuning uses 50,000 images of a disjoint ImageNet-50k split, and narrow-data fine-tuning uses 50,000 Food101 training images. Both run for 5,000 updates with the source-training optimizer and schedule (Appendix~\ref{app:training}) and contain no term that targets the watermark. We measure the zero-shot top-1 accuracy on the ImageNet validation set for broad-data fine-tuning and on the Food101 test set for narrow-data fine-tuning as the target task gain. We also report the nine-metric average to measure overall utility change.

\subsection{Extraction}
\label{sec:extraction}
An extraction attacker aims for a student that matches the teacher's utility without carrying its signature. Distilling a watermarked CLIP teacher incurs the cost of querying the teacher and training a student. Alternatively, an attacker can deploy a public pretrained checkpoint for classification and retrieval tasks. The original CLIP models were pretrained on 400 million image-text pairs~\cite{radford2021learning} and a student could not reproduce the teacher even after a million queries~\cite{yang2024clipkd}. The OpenCLIP RN50 checkpoint pretrained on the 15 million pairs of YFCC15M~\cite{ilharco_gabriel_2021_5143773} scores 25.66 points below OpenAI's RN50 in nine-metric average. An attacker training a student from scratch would thus need a query budget at pretraining scale.

Our realistic attacker instead starts from a public pretrained checkpoint and uses the teacher's responses on our CC3M-25 dataset to learn how the teacher scores image-text pairs, under a limited budget of 50,000 query images and 10,000 student updates. We pair each teacher with a public student of a different architecture, and each OpenAI teacher except RN50x4 also with a same-architecture OpenCLIP checkpoint~\cite{ilharco_gabriel_2021_5143773}, giving 13 pairs. As the strongest attack, each teacher is also distilled into a primary student that shares its architecture and starts from $M_0$, which differs from the teacher only by watermark training. This attack is unrealistic because $M_0$ is never released.

We distill with image-and-text embedding distillation, which matches embeddings, and pairwise-similarity distillation, which matches scores. For a batch of $J$ query images $x_j$ and texts $p_j$, the two distillation terms between a student $M'$ and the teacher $M_w$ are
\begin{equation}
    \begin{aligned}
    \mathcal D_{\mathrm{emb}}=\frac1J\sum_{j=1}^{J}\bigl[&2-\langle v_{M'}(x_j),v_{M_w}(x_j)\rangle\\
    &-\langle t_{M'}(p_j),t_{M_w}(p_j)\rangle\bigr],
    \end{aligned}
\end{equation}
\begin{equation}
    \mathcal D_{\mathrm{sim}}=\tfrac12\bigl[\mathrm{CE}(S_{M'},S_{M_w})+\mathrm{CE}(S_{M'}^{\top},S_{M_w}^{\top})\bigr],
\end{equation}
where the targets of $\mathrm{CE}$ are the row-wise softmax distributions of $S_{M_w}$. The student minimizes $\mathcal L_{\mathrm{CLIP}}+10\,\mathcal D$ with $\mathcal D=\mathcal D_{\mathrm{emb}}$ or $\mathcal D_{\mathrm{sim}}$.

All 13 pairs from other public checkpoints use full-model pairwise-similarity distillation, and the eight of them with equal embedding dimensions also use image-and-text embedding distillation and can be verified with embedding access. The primary students use both objectives under both attack scopes, and under full-model updates also with 12,500 and 25,000 query images (Table~\ref{tab:extraction-budget}). For every student, we measure its gain in utility over its own starting checkpoint and test whether distillation transfers the teacher's private prompt preferences. Zero-shot top-1 accuracy on the ImageNet validation set serves as a held-out fidelity readout.

\subsection{Pruning}
Global magnitude pruning independently zeroes the smallest-magnitude 5\% to 25\% of encoder weight-matrix entries within the attacked scope, in steps of 5\%.

\begin{figure}[!t]
\centering
\includegraphics[width=1\columnwidth]{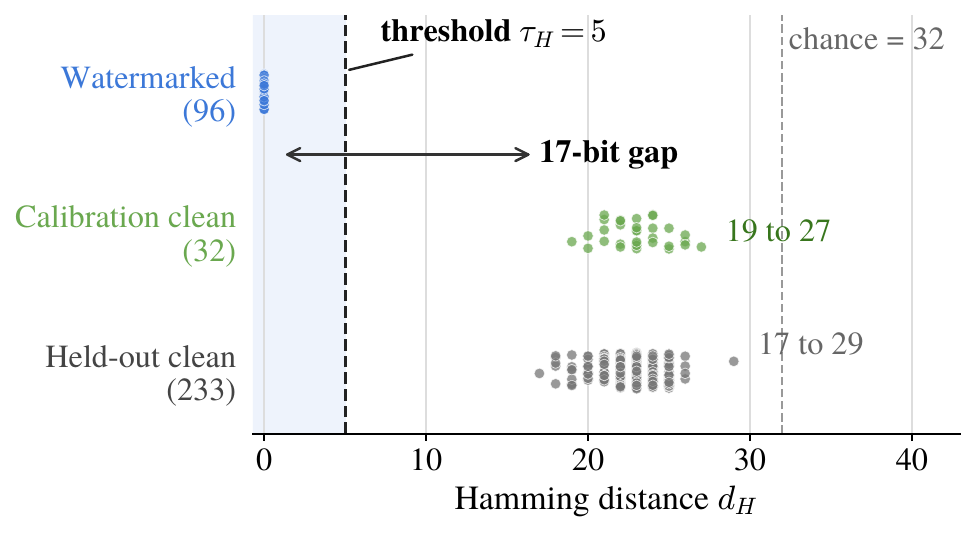}
\caption{Hamming distances of the 96 watermarked models and the 265 clean models, with the threshold $\tau_H$. Watermarked models are tested against their own signatures, and each clean model is shown at its smallest distance to any of the 96 signatures under either interface.}
\label{fig:hamming}
\end{figure}

\subsection{Adaptive attacks}
Adaptive attacks receive additional public knowledge but no private verifier component. We test four settings. Overwriting, adversarial prompt tuning, and public prompt-pair neutralization add one term to $\mathcal L_{\mathrm{CLIP}}$ on the ImageNet-50k split of broad-data fine-tuning and run for 5,000 updates. \emph{Watermark overwriting} embeds an attacker-owned 64-bit signature into $M_w$, built from 64 public images, random target bits, and a pair of ordinary CLIP templates. With target sign $\sigma'_i\in\{-1,+1\}$ and A/B gap $\delta'_i$ of the attacker's key $x'_i$ under $M'$, it minimizes
\begin{equation}
    \mathcal L_{\mathrm{CLIP}}+\frac{1}{|\mathcal K'|}\sum_{i\in\mathcal K'}\bigl[10-\sigma'_i\delta'_i\bigr]_+ ,
\end{equation}
where $\mathcal K'$ holds the attacker keys in a batch. \emph{Adversarial prompt tuning} suppresses the A/B score gap of one randomly chosen pair of ordinary CLIP templates on public images. \emph{Public prompt-pair neutralization} cycles through 512 fresh prompt pairs that use our public stems and suffix lengths with words from a separate 516-word vocabulary, which shares no word with our lexicon, and suppresses their A/B score gaps on public images without access to the realized private pair. Both minimize
\begin{equation}
    \mathcal L_{\mathrm{CLIP}}+\frac1J\sum_{j=1}^{J}\bigl|\delta'_j\bigr|, \label{eq:neutralize}
\end{equation}
where $\delta'_j$ is the A/B gap of the current pair on public image $x_j$ with its ground-truth class under $M'$, in scaled-logit units for adversarial prompt tuning and as a cosine difference for neutralization. \emph{CleanCLIP}~\cite{bansal2023cleanclip} fine-tunes the full model, including BatchNorm, on 50,000 CC3M-25 image-caption pairs with its multimodal and unimodal objectives for 5,000 updates,
\begin{equation}
    \mathcal L_{\mathrm{CLIP}}+\tfrac12\bigl[\mathrm{CE}(S_{v\tilde v},I)+\mathrm{CE}(S_{t\tilde t},I)\bigr],
\end{equation}
where $S_{v\tilde v}$ and $S_{t\tilde t}$ are the scaled similarities between the image or caption embeddings and those of their augmented views.

\subsection{Leakage attacks}
\label{sec:leakage-attacks}
Leakage attacks test which verifier secrets must remain private. Under \emph{25\% key-image leakage} and \emph{100\% key-image leakage}, the attacker receives 16 or all 64 key images but not the private prompt pair or target bits, labels them with $M_0$, and fine-tunes on them using ordinary class supervision. This attack minimizes $\mathcal L_{\mathrm{CLIP}}$ on public batches plus $\mathcal L_{\mathrm{CLIP}}$ on batches of the leaked images, each paired with its $M_0$ label in a template. Under \emph{prompt-pair leakage}, the attacker receives the exact private prompt pair but no key images or target bits and directly neutralizes that A/B comparison on public images. It minimizes \eqref{eq:neutralize} with the exact private pair and $\delta'_j$ in scaled-logit units. Comparing these conditions separates leakage of verification inputs from leakage of the private prompt direction.

\begin{table*}[t]
\caption{Classification and retrieval utility averaged over eight backbones. All methods are evaluated using the same classification and retrieval protocol. Retrieval entries report text-to-image/image-to-text Recall@5. Average $\Delta_0$ is measured relative to $M_0$.}
\label{tab:utility}
\centering
\footnotesize
\setlength{\tabcolsep}{5.5pt}
\begin{tabular}{@{}lcccccccc@{}}
\toprule
Method & CIFAR-10 & CIFAR-100 & DTD & Food101 & OxfordPets & MS-COCO & Flickr30k & Avg. $\Delta_0$ \\
\midrule
Original $M_0$ & 86.78 & 61.77 & 49.70 & 85.87 & 87.31 & 61.41 / 78.64 & 86.67 / 96.47 & 0.00 \\
MAT & 83.21 & 57.80 & 47.05 & 74.74 & 85.20 & 48.96 / 59.25 & 77.94 / 86.05 & $-8.27$ \\
SSL-WM & 83.12 & 57.22 & 47.20 & 74.55 & 85.18 & 49.02 / 59.64 & 77.63 / 86.45 & $-8.29$ \\
SSL-Guard & 86.31 & 61.68 & 49.43 & 85.34 & 87.20 & 61.37 / 78.51 & 86.72 / 96.20 & $-0.21$ \\
SWAP & 83.50 & 57.40 & 47.49 & 80.03 & 85.54 & 48.50 / 68.39 & 75.99 / 90.46 & $-6.37$ \\
\textbf{Ours} & \textbf{87.43} & \textbf{63.11} & \textbf{49.89} & \textbf{85.42} & \textbf{87.41} & \textbf{62.80 / 78.88} & \textbf{88.06 / 96.71} & $\boldsymbol{+0.57}$ \\
\bottomrule
\end{tabular}
\end{table*}

\section{Results and Analysis}
\label{sec:results}

\subsection{Source verification on watermarked and clean models}
\label{sec:source-verification}

All 96 watermarked models satisfy $d_H\leq\tau_H$ with returned scores and with embedding access, and all 96 recover all 64 bits (Fig.~\ref{fig:hamming}). Against the 96 signatures, the 32 calibration models lie between 19 and 48 errors in individual tests, and the 233 held-out clean models lie between 17 and 50. None of the 22,280 held-out tests with returned scores and 6,084 with embedding access accepts a clean model. The closest of these tests, at 17, lies 12 bits above $\tau_H$. Against the other 95 signatures, no watermarked model is accepted in 9,120 tests with returned scores or 2,784 with embedding access, where $d_H$ ranges from 17 to 49. The nearest watermarked and clean observations are 17 bit errors apart.

\subsection{Prompt-preference supervision preserves utility}

Table~\ref{tab:utility} reports absolute utility and $\Delta_0$ on the eight backbones shared with the baselines, while Table~\ref{tab:construction-family} isolates the matched-control effect across all 96 constructions. On these eight backbones, our method has Average $\Delta_0=+0.57$ and Average $\Delta_c=-0.16$, while MAT, SSL-WM, SSL-Guard, and SWAP have Average $\Delta_0$ of $-8.27$, $-8.29$, $-0.21$, and $-6.37$. Across all 96 watermarked models, Average $\Delta_c$ is $-0.17\pm0.21$ and Average $\Delta_0$ is $+0.48\pm0.41$ percentage points (mean $\pm$ sample SD). The difference $\Delta_0-\Delta_c$ measures ordinary construction training.

\begin{table}[!t]
\centering
\caption{Ownership and Average $\Delta$ by construction family. Differences are percentage points over nine utility metrics.}
\label{tab:construction-family}
\footnotesize
\setlength{\tabcolsep}{3.5pt}
\begin{tabular}{lrrrr}
\toprule
Family & $n$ & Mean $d_H$ & $\Delta_0$ & $\Delta_c$ \\
\midrule
ImageNet-50k & 80 & 0.00 & $+0.51$ & $-0.17$ \\
CC3M-25 & 8 & 0.00 & $+0.21$ & $-0.22$ \\
CC3M-50 & 8 & 0.00 & $+0.45$ & $-0.11$ \\
\midrule
All & 96 & 0.00 & $+0.48$ & $-0.17$ \\
\bottomrule
\end{tabular}
\end{table}

\subsection{Comparison with ownership baselines}
Table~\ref{tab:baseline} compares all methods on the eight shared backbones. Our method verifies all eight watermarked models and accepts none of the eight matched clean controls. MAT, SSL-WM, SSL-Guard, and SWAP each verify all eight watermarked models and accept 0, 1, 4, and 0 of the eight matched clean controls. Under narrow-data fine-tuning and overwriting, our method retains every signature in both scopes and is the only method that does so while accepting no matched clean control and improving utility over $M_0$.

\begin{table}[!t]
\centering
\caption{Comparison on eight backbones. WSR/FPR report source ownership success and the false-positive rate on the matched clean controls. FT and OW report WSR (\%) under narrow-data fine-tuning and watermark overwriting. V/F denotes visual-encoder/full-model scope.}
\label{tab:baseline}
\footnotesize
\setlength{\tabcolsep}{3pt}
\begin{tabular}{@{}lccccc@{}}
\toprule
Method & WSR (\%) & FPR (\%) & $\Delta_0$ & FT V/F & OW V/F \\
\midrule
MAT       & 100.00 & 0.00 & $-8.27$ & 75/62.5 & 0/0 \\
SSL-WM    & 100.00 & 12.50 & $-8.29$ & 100/100 & 100/100 \\
SSL-Guard & 100.00 & 50.00 & $-0.21$ & 50/75 & 50/75 \\
SWAP      & 100.00 & 0.00 & $-6.37$ & 50/37.5 & 25/12.5 \\
\textbf{Ours} & \textbf{100.00} & \textbf{0.00} & $\boldsymbol{+0.57}$ & \textbf{100/100} & \textbf{100/100} \\
\bottomrule
\end{tabular}
\end{table}

\subsection{Fine-tuning preserves ownership during task adaptation}

\begin{figure*}[!t]
\centering
\includegraphics[width=\textwidth]{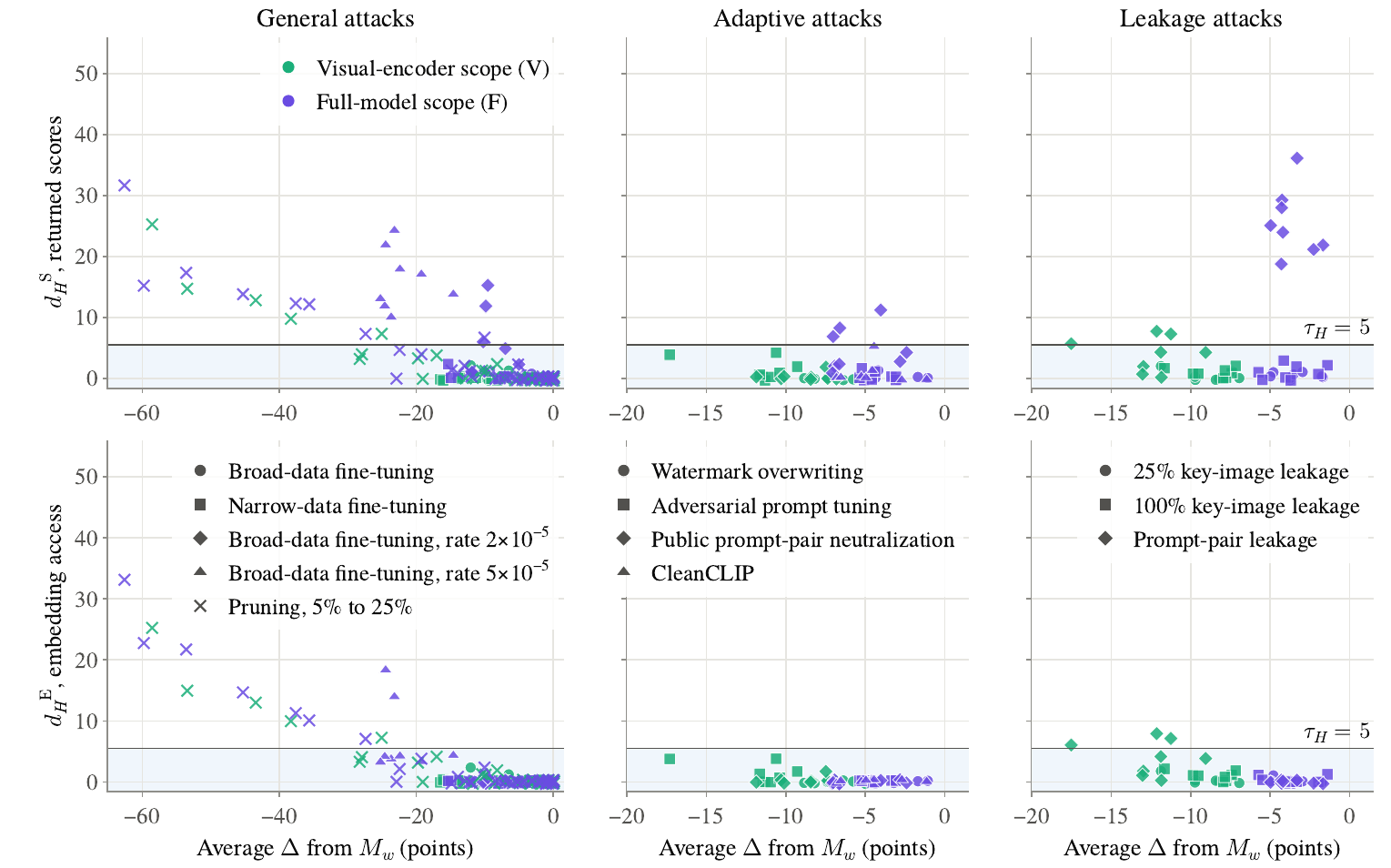}
\caption{Hamming distance against utility change for every attacked copy of $M_w$ on the eight backbones, with returned scores (top) and embedding access (bottom). Average $\Delta$ is measured from the unattacked $M_w$. Points at or below $\tau_H$ retain the signature.}
\label{fig:attack-tradeoff}
\end{figure*}
Fig.~\ref{fig:attack-tradeoff} places every attacked copy of $M_w$ by its Hamming distance and utility change, and Table~\ref{tab:extraction} reports the extraction students. Both broad- and narrow-data fine-tuning retain all eight signatures (Table~\ref{tab:fine-tuning}) under both attack scopes and both verification interfaces. Broad-data fine-tuning increases ImageNet top-1 from 69.39 to 72.74/74.78 for V/F, with worst $d_H=2/1$ with returned scores and $2/0$ with embedding access. Narrow-data fine-tuning increases Food101 top-1 from 85.42 to 90.07/91.05, with worst $d_H=0/2$ and $0/0$. Both attacks therefore raise target accuracy by 3.35 to 5.62 points without removing a signature, while the nine-metric average falls by 8.65/3.34 and 12.00/8.23 points.

\begin{table}[!t]
\centering
\caption{Fine-tuning on eight backbones at $5\times10^{-6}$. S/E denotes verification with returned scores/embedding access. WSR is 100\% under both interfaces in every condition. Target top-1 uses ImageNet validation (broad) or Food101 test (narrow). Average $\Delta$ is the nine-metric change from $M_w$ in percentage points. Only Food101 is among the nine metrics.}
\label{tab:fine-tuning}
\footnotesize
\setlength{\tabcolsep}{2pt}
\renewcommand{\arraystretch}{1.2}
\begin{tabular*}{\columnwidth}{@{\extracolsep{\fill}}lcccc@{}}
\toprule
 & \multicolumn{2}{c}{Visual encoder only} & \multicolumn{2}{c}{Full model} \\
\cmidrule(lr){2-3}\cmidrule(l){4-5}
Metric & Broad & Narrow & Broad & Narrow \\
\midrule
Worst $d_H^{\mathrm{S}}$ & 2 & 0 & 1 & 2 \\
Worst $d_H^{\mathrm{E}}$ & 2 & 0 & 0 & 0 \\
Target top-1 before (\%) & 69.39 & 85.42 & 69.39 & 85.42 \\
Target top-1 after (\%) & 72.74 & 90.07 & 74.78 & 91.05 \\
Average $\Delta$ & $-8.65$ & $-12.00$ & $-3.34$ & $-8.23$ \\
Average $\Delta$ exc. target & $-8.65$ & $-14.08$ & $-3.34$ & $-9.96$ \\
\bottomrule
\end{tabular*}
\end{table}

\begin{table*}[!t]
\centering
\caption{Extraction with 50,000 query images and 10,000 updates. Gap is the student's starting nine-metric average minus the teacher's, and Gain is its final minus starting average. S/E denotes verification with returned scores/embedding access, and n/a marks unequal embedding dimensions. (a) averages the eight primary students per attack scope and gives the worst $d_H$ of the eight. Their mean ImageNet top-1 is 68.26\% to 69.35\%, against 69.39\% for the teachers. (b) shows 8 of the 13 pairs from other public checkpoints under full-model updates, and Table~\ref{tab:extraction-all} lists all 13. Students tagged with their pretraining data are OpenCLIP checkpoints, and the others are OpenAI CLIP.}
\label{tab:extraction}
\footnotesize
\setlength{\tabcolsep}{5.5pt}
\begin{tabular}{@{}llccccccccc@{}}
\toprule
 & & \multicolumn{3}{c}{Start, nine-metric avg.} & \multicolumn{3}{c}{Pairwise-similarity} & \multicolumn{3}{c}{Image-and-text embedding}\\
\cmidrule(lr){3-5}\cmidrule(lr){6-8}\cmidrule(l){9-11}
Teacher & Student & Teacher & Student & Gap & Gain & $d_H^{\mathrm{S}}$ & $d_H^{\mathrm{E}}$ & Gain & $d_H^{\mathrm{S}}$ & $d_H^{\mathrm{E}}$\\
\midrule
\multicolumn{11}{@{}l}{\textit{(a) Primary students from $M_0$}}\\
Mean of 8 & $M_0$, V & 77.75 & 77.18 & $-0.57$ & $+0.79$ & 2 & 2 & $-0.63$ & 2 & 2 \\
Mean of 8 & $M_0$, F & 77.75 & 77.18 & $-0.57$ & $+1.18$ & 6 & 2 & $-0.07$ & 0 & 0 \\
\midrule
\multicolumn{11}{@{}l}{\textit{(b) Students from other public checkpoints}}\\
RN50 & RN50 (YFCC15M) & 69.64 & 42.90 & $-26.74$ & $+3.81$ & 31 & 29 & $-11.54$ & 31 & 20 \\
RN101 & RN101 (YFCC15M) & 71.76 & 44.12 & $-27.64$ & $+3.13$ & 33 & 36 & $-16.10$ & 29 & 24 \\
ViT-B/32 & RN50 & 74.85 & 68.56 & $-6.30$ & $-0.11$ & 24 & n/a & n/a & n/a & n/a \\
ViT-L/14 & RN50 & 82.43 & 68.56 & $-13.87$ & $-1.78$ & 37 & n/a & n/a & n/a & n/a \\
\midrule
RN101 & ViT-B/16 & 71.76 & 77.08 & $+5.32$ & $-1.98$ & 24 & 33 & $-40.80$ & 32 & 7 \\
ViT-L/14 & ViT-L/14 (LAION-2B) & 82.43 & 85.77 & $+3.34$ & $-2.41$ & 38 & 35 & $-42.84$ & 30 & 21 \\
ViT-B/16 & ViT-B/16 (LAION-2B) & 77.97 & 82.08 & $+4.11$ & $-4.01$ & 23 & 34 & $-43.55$ & 29 & 16 \\
ViT-B/32 & ViT-B/32 (LAION-2B) & 74.85 & 80.26 & $+5.41$ & $-5.34$ & 21 & 35 & $-46.13$ & 31 & 18 \\
\bottomrule
\end{tabular}
\end{table*}

\subsection{Extraction from public checkpoints yields little utility gain}
Table~\ref{tab:extraction}(b) compares each public student before and after distillation on 50,000 query images for 10,000 updates, and Table~\ref{tab:extraction-all} lists all 13 pairs. In 6 of the 13 pairs, the public student already exceeds its watermarked teacher by 2.89 to 7.45 points in nine-metric average before any query, so the attacker holds a better model than the teacher without distillation. Pairwise-similarity distillation lowers all six, by 1.85 to 5.34 points. OpenCLIP ViT-B/32, for example, starts at 80.26 against its OpenAI teacher's 74.85 and ends at 74.92, 0.07 points above the teacher but 5.34 below its own starting point.

In the other 7 pairs, the student starts 2.77 to 27.64 points below its teacher. Four of them improve by 1.03 to 3.81 points, three lose 0.11 to 1.78 points, and all seven end below their teachers. The student also minimizes $\mathcal L_{\mathrm{CLIP}}$ on the query captions, so these changes combine both training terms. The closest student, OpenAI ViT-L/14 distilled from the SigLIP teacher, rises from 81.83 to 82.86, 1.74 points below the teacher, and fails verification with $d_H=25$ with returned scores and $d_H=33$ with embedding access. No student from another public checkpoint passes verification, with $d_H\geq21$ with returned scores.

Image-and-text embedding distillation lowers each of the eight eligible students by 11.54 to 46.13 points, including the four that start 3.34 to 5.41 points above their teachers and end 35.47 to 40.72 points below them. The same eight students end 15.35 to 40.79 points higher under pairwise-similarity distillation, so moving a pretrained student into the teacher's coordinates destroys much of the utility it started with.

Table~\ref{tab:extraction}(a) reports the primary students, which start from $M_0$. None passes verification before training. After 10,000 updates, image-and-text embedding distillation transfers all eight signatures under both attack scopes and both verification interfaces. Pairwise-similarity distillation transfers all eight with embedding access under both scopes, and with returned scores eight under V and six under F, where RN50x4 and ViT-L/14 reach $d_H=6$. Primary students differ from their teachers by 0.20 to 1.92 points per metric on average, against at least 2.73 for every student from another public checkpoint. The only students that approach the teacher's utility across the nine metrics therefore start from the unreleased $M_0$, and they carry the signature.

\subsection{Pruning removes ownership only after substantial utility loss}
Magnitude pruning trades ownership against utility (Table~\ref{tab:pruning}). All eight signatures survive 5\% and 10\% pruning in both scopes and under both interfaces, with Average $\Delta$ no worse than $-4.00$. The first verification failure in the sweep occurs at 15\% full-model pruning. RN50 fails under both interfaces and loses 37.60 points in its nine-metric average. The other seven checkpoints still verify under both interfaces, and the mean loss across all eight is 11.66 points. At 20\%, WSR falls to 75\%/75\% under both interfaces, at Average $\Delta=-17.29/{-20.63}$. At 25\%, WSR falls to 62.5\%/37.5\% with returned scores and 62.5\%/50\% with embedding access, while Average $\Delta$ reaches $-25.63/{-29.53}$. At 25\% full-model pruning, ViT-L/14 loses 10.05 points in its nine-metric average and fails verification with returned scores ($d_H^{\mathrm{S}}=7$), while it still verifies with embedding access ($d_H^{\mathrm{E}}=2$).

\begin{table}[!t]
\centering
\caption{Global magnitude pruning on eight backbones. S/E denotes verification with returned scores/embedding access. Average $\Delta$ is the nine-metric change from $M_w$ in percentage points.}
\label{tab:pruning}
\footnotesize
\setlength{\tabcolsep}{2pt}
\begin{tabular*}{\columnwidth}{@{\extracolsep{\fill}}>{\raggedright\arraybackslash}p{80pt}ccccr@{}}
\toprule
 & \multicolumn{2}{c}{Returned scores} & \multicolumn{2}{c}{Embedding access} & \\
\cmidrule(lr){2-3}\cmidrule(l){4-5}
 & WSR & Worst & WSR & Worst & Avg. \\
Pruned & (\%) & $d_H^{\mathrm{S}}$ & (\%) & $d_H^{\mathrm{E}}$ & $\Delta$ \\
\midrule
\multicolumn{6}{@{}l}{\emph{Visual encoder only}} \\
5\% & 100 & 0 & 100 & 0 & $-0.49$ \\
10\% & 100 & 1 & 100 & 1 & $-3.01$ \\
15\% & 100 & 3 & 100 & 3 & $-9.44$ \\
20\% & 75 & 13 & 75 & 13 & $-17.29$ \\
25\% & 62.5 & 25 & 62.5 & 25 & $-25.63$ \\
\midrule[0.35pt]
\multicolumn{6}{@{}l}{\emph{Full model}} \\
5\% & 100 & 0 & 100 & 0 & $-0.91$ \\
10\% & 100 & 1 & 100 & 0 & $-4.00$ \\
15\% & 87.5 & 12 & 87.5 & 11 & $-11.66$ \\
20\% & 75 & 17 & 75 & 22 & $-20.63$ \\
25\% & 37.5 & 32 & 50 & 33 & $-29.53$ \\
\bottomrule
\end{tabular*}
\end{table}

\subsection{Adaptive attacks leave the signature verifiable with embedding access}
Watermark overwriting leaves all eight original signatures accepted (Table~\ref{tab:adaptive}) under both attack scopes and both verification interfaces, with worst $d_H=0/1$ and Average $\Delta=-7.11/{-3.32}$. Adversarial prompt tuning also leaves every signature accepted, with worst $d_H=4/2$ and Average $\Delta=-11.62/{-4.27}$. Public prompt-pair neutralization leaves every signature accepted under V, with worst $d_H=2$. Under F, embedding access still accepts all eight at $d_H=0$, while returned scores accept five, with RN50, RN50x4, and SigLIP 2 reaching $d_H=8$, 7, and 11. Its Average $\Delta$ is $-8.85/{-5.44}$. CleanCLIP leaves every signature accepted, with worst $d_H=5$ with returned scores and 0 with embedding access, at Average $\Delta=-4.55$. Every returned-score failure occurs under F, where the attack also updates the text encoder that produces the returned scores. With embedding access, which uses the released text embeddings, all eight signatures pass under every adaptive attack.

\begin{table}[!t]
\centering
\caption{Adaptive attacks on eight backbones, evaluated against their original signatures. S/E denotes verification with returned scores/embedding access. CleanCLIP trains the full model including BatchNorm. Average $\Delta$ is the nine-metric change from $M_w$ in percentage points.}
\label{tab:adaptive}
\footnotesize
\setlength{\tabcolsep}{2pt}
\begin{tabular*}{\columnwidth}{@{\extracolsep{\fill}}>{\raggedright\arraybackslash}p{80pt}ccccr@{}}
\toprule
 & \multicolumn{2}{c}{Returned scores} & \multicolumn{2}{c}{Embedding access} & \\
\cmidrule(lr){2-3}\cmidrule(l){4-5}
 & WSR & Worst & WSR & Worst & Avg. \\
Attack & (\%) & $d_H^{\mathrm{S}}$ & (\%) & $d_H^{\mathrm{E}}$ & $\Delta$ \\
\midrule
\multicolumn{6}{@{}l}{\emph{Visual encoder only}} \\
Watermark overwriting & 100 & 0 & 100 & 0 & $-7.11$ \\
Adversarial prompt~tuning & 100 & 4 & 100 & 4 & $-11.62$ \\
Public prompt-pair neutralization & 100 & 2 & 100 & 2 & $-8.85$ \\
\midrule[0.35pt]
\multicolumn{6}{@{}l}{\emph{Full model}} \\
Watermark overwriting & 100 & 1 & 100 & 0 & $-3.32$ \\
Adversarial prompt~tuning & 100 & 2 & 100 & 0 & $-4.27$ \\
Public prompt-pair neutralization & 62.5 & 11 & 100 & 0 & $-5.44$ \\
CleanCLIP & 100 & 5 & 100 & 0 & $-4.55$ \\
\bottomrule
\end{tabular*}
\end{table}

\subsection{Prompt-pair disclosure defines the observed leakage boundary}
Table~\ref{tab:leakage} separates leakage of key images from leakage of the private prompt pair. Revealing either 16 or all 64 key images without the prompt pair or target bits removes no signature under either attack scope or verification interface. Even with all key images, worst $d_H$ is 2/3 with returned scores and 2/1 with embedding access, at Average $\Delta=-8.66/{-3.73}$. Revealing the exact private prompt pair while withholding all key images and target bits reduces WSR to 62.5\% under V with both interfaces, at Average $\Delta=-12.47$. Under F, it reduces WSR to 0\% with returned scores, while embedding access still accepts all eight signatures at $d_H=0$. Prompt-pair confidentiality is therefore the critical verifier-custody requirement under the evaluated leakage model.

\begin{table}[!t]
\centering
\caption{Verifier leakage on eight backbones. S/E denotes verification with returned scores/embedding access. Leaking 16 or 64 images reveals 25\% or 100\% of the keys. Average $\Delta$ is the nine-metric change from $M_w$ in percentage points.}
\label{tab:leakage}
\footnotesize
\setlength{\tabcolsep}{2pt}
\begin{tabular*}{\columnwidth}{@{\extracolsep{\fill}}>{\raggedright\arraybackslash}p{80pt}ccccr@{}}
\toprule
 & \multicolumn{2}{c}{Returned scores} & \multicolumn{2}{c}{Embedding access} & \\
\cmidrule(lr){2-3}\cmidrule(l){4-5}
 & WSR & Worst & WSR & Worst & Avg. \\
Material revealed & (\%) & $d_H^{\mathrm{S}}$ & (\%) & $d_H^{\mathrm{E}}$ & $\Delta$ \\
\midrule
\multicolumn{6}{@{}l}{\emph{Visual encoder only}} \\
16 key images & 100 & 2 & 100 & 2 & $-8.77$ \\
64 key images & 100 & 2 & 100 & 2 & $-8.66$ \\
Private prompt pair & 62.5 & 8 & 62.5 & 8 & $-12.47$ \\
\midrule[0.35pt]
\multicolumn{6}{@{}l}{\emph{Full model}} \\
16 key images & 100 & 1 & 100 & 1 & $-3.40$ \\
64 key images & 100 & 3 & 100 & 1 & $-3.73$ \\
Private prompt pair & 0 & 36 & 100 & 0 & $-3.66$ \\
\bottomrule
\end{tabular*}
\end{table}

\subsection{Construction ablations}
\label{sec:construction-ablations}
Table~\ref{tab:construction-ablations} removes one component of the construction at a time on the six OpenAI backbones, with the same ImageNet-50k split, initialization, and private prompt pair as the full method. Three variants drop $\mathcal L_{\mathrm{cg}}$, $\mathcal L_{\mathrm{pg}}$, or $\mathcal L_{\mathrm{JS}}$ from \eqref{eq:total_loss}. Two variants replace low-gap key selection but keep each key's pseudo-class and target bit, using either images drawn uniformly at random from that class or the images of that class with the largest $|\delta_{M_0}(x)|$. Each variant has its own matched clean control, which shares its keys and data and stops at its selected update. We evaluate the variants at construction only, under both verification interfaces and on the nine utility metrics. Without $\mathcal L_{\mathrm{pg}}$, no signature forms, with $d_H$ between 24 and 35 and no qualifying checkpoint. Without $\mathcal L_{\mathrm{cg}}$, every signature verifies, but three of the six runs never reach a qualifying checkpoint because 1 to 6 keys leave their pseudo-class. Without $\mathcal L_{\mathrm{JS}}$, every signature verifies, but Average $\Delta_0$ falls from $+0.74$ to $-0.72$. Random and high-gap keys verify every signature, with Average $\Delta_0$ of $+0.67$ and $+0.77$.

\begin{table}[!t]
\centering
\caption{Construction ablations on six OpenAI CLIP backbones. S/E denotes verification with returned scores/embedding access. $\Delta_0$ and $\Delta_c$ are Average $\Delta$ over nine utility metrics.}
\label{tab:construction-ablations}
\footnotesize
\setlength{\tabcolsep}{4.5pt}
\begin{tabular}{@{}lcccccc@{}}
\toprule
 & \multicolumn{2}{c}{WSR (\%)} & \multicolumn{2}{c}{Worst} & & \\
\cmidrule(lr){2-3}\cmidrule(lr){4-5}
Variant & S & E & $d_H^{\mathrm{S}}$ & $d_H^{\mathrm{E}}$ & $\Delta_0$ & $\Delta_c$ \\
\midrule
Full method & 100 & 100 & 0 & 0 & $+0.74$ & $-0.16$ \\
Without $\mathcal L_{\mathrm{cg}}$ & 100 & 100 & 0 & 0 & $+0.80$ & $-0.14$ \\
Without $\mathcal L_{\mathrm{pg}}$ & 0 & 0 & 35 & 35 & $+0.98$ & $+0.03$ \\
Without $\mathcal L_{\mathrm{JS}}$ & 100 & 100 & 0 & 0 & $-0.72$ & $+0.51$ \\
Random keys & 100 & 100 & 0 & 0 & $+0.67$ & $-0.26$ \\
High-gap keys & 100 & 100 & 0 & 0 & $+0.77$ & $-0.11$ \\
\bottomrule
\end{tabular}
\end{table}

\subsection{Attack-strength ablations}
\label{sec:attack-ablations}

Table~\ref{tab:ft-strength} varies the learning rate of full-model broad-data fine-tuning, which runs for 5,000 updates on a disjoint ImageNet-50k split. Raising the rate from $5\times10^{-6}$ to $2\times10^{-5}$ lowers the ImageNet gain from 5.39 to 4.52 points and Average $\Delta$ from $-3.34$ to $-9.39$. At $2\times10^{-5}$, all eight checkpoints verify with embedding access and five verify with returned scores. The three that fail with returned scores lose 9.56 points (ViT-L/14), 9.86 points (ViT-B/32), and 10.25 points (RN50x4) in their nine-metric averages. The 9.39-point loss is the mean across all eight checkpoints. At $5\times10^{-5}$, the ImageNet gain falls to 1.36 points and Average $\Delta$ to $-22.18$, and returned scores accept none of the signatures while embedding access accepts six.

\begin{table}[!t]
\centering
\caption{Learning rate of full-model broad-data fine-tuning on eight backbones. S/E denotes verification with returned scores/embedding access. Average $\Delta$ is measured from the unattacked $M_w$ over nine utility metrics.}
\label{tab:ft-strength}
\footnotesize
\setlength{\tabcolsep}{3pt}
\begin{tabular}{@{}lcccccc@{}}
\toprule
 & \multicolumn{2}{c}{WSR (\%)} & \multicolumn{2}{c}{Worst} & & \\
\cmidrule(lr){2-3}\cmidrule(lr){4-5}
Rate & S & E & $d_H^{\mathrm{S}}$ & $d_H^{\mathrm{E}}$ & Average $\Delta$ & ImageNet top-1 \\
\midrule
$5\times10^{-6}$ & 100 & 100 & 1 & 0 & $-3.34$ & $69.39\!\to\!74.78$ \\
$2\times10^{-5}$ & 62.5 & 100 & 15 & 1 & $-9.39$ & $69.39\!\to\!73.92$ \\
$5\times10^{-5}$ & 0 & 75 & 24 & 18 & $-22.18$ & $69.39\!\to\!70.76$ \\
\bottomrule
\end{tabular}
\end{table}

Table~\ref{tab:extraction-budget} varies the query budget and the evaluated update of the primary students under full-model distillation. Image-and-text embedding distillation transfers all eight signatures under both interfaces at every budget and update. With pairwise-similarity distillation, embedding access verifies all eight at 10,000 updates for every budget and six or eight at 5,000, while returned scores accept three to seven. For the 13 students from other public checkpoints, the nine-metric average is higher at 5,000 updates than at 10,000 in every case, and five students exceed their own starting point at 5,000 updates against four at 10,000. The largest gain at either update is 4.48 points, for OpenCLIP RN50 at 5,000 updates. At both 5,000 and 10,000 updates, all six students that started above their teachers remained above them, none of the seven that started below caught up, and no student passed verification.

\begin{table}[!t]
\centering
\caption{Full-model distillation into the primary students on eight backbones, at each query budget and evaluated update of the 10,000-update schedule. S/E denotes verification with returned scores/embedding access. Average $\Delta$ is measured from the teacher $M_w$ over nine utility metrics.}
\label{tab:extraction-budget}
\footnotesize
\setlength{\tabcolsep}{4pt}
\begin{tabular}{@{}lrrccccr@{}}
\toprule
 & Query & Evaluated & \multicolumn{2}{c}{WSR (\%)} & \multicolumn{2}{c}{Worst} & \\
\cmidrule(lr){4-5}\cmidrule(lr){6-7}
Objective & images & update & S & E & $d_H^{\mathrm{S}}$ & $d_H^{\mathrm{E}}$ & Average $\Delta$\\
\midrule
$\mathcal D_{\mathrm{emb}}$ & 12,500 & 5,000  & 100 & 100 & 1 & 0 & $-0.41$\\
$\mathcal D_{\mathrm{emb}}$ & 12,500 & 10,000 & 100 & 100 & 1 & 0 & $-0.54$\\
$\mathcal D_{\mathrm{emb}}$ & 25,000 & 5,000  & 100 & 100 & 0 & 1 & $-0.44$\\
$\mathcal D_{\mathrm{emb}}$ & 25,000 & 10,000 & 100 & 100 & 0 & 0 & $-0.60$\\
$\mathcal D_{\mathrm{emb}}$ & 50,000 & 5,000  & 100 & 100 & 2 & 1 & $-0.51$\\
$\mathcal D_{\mathrm{emb}}$ & 50,000 & 10,000 & 100 & 100 & 0 & 0 & $-0.64$\\
\midrule
$\mathcal D_{\mathrm{sim}}$ & 12,500 & 5,000  & 37.5 & 75 & 18 & 9 & $+0.83$\\
$\mathcal D_{\mathrm{sim}}$ & 12,500 & 10,000 & 50 & 100 & 11 & 5 & $+0.85$\\
$\mathcal D_{\mathrm{sim}}$ & 25,000 & 5,000  & 75 & 75 & 12 & 7 & $+0.72$\\
$\mathcal D_{\mathrm{sim}}$ & 25,000 & 10,000 & 87.5 & 100 & 6 & 3 & $+0.70$\\
$\mathcal D_{\mathrm{sim}}$ & 50,000 & 5,000  & 75 & 100 & 12 & 3 & $+0.67$\\
$\mathcal D_{\mathrm{sim}}$ & 50,000 & 10,000 & 75 & 100 & 6 & 2 & $+0.62$\\
\bottomrule
\end{tabular}
\end{table}

\section{Limitations}
\label{sec:limitations}
\emph{Returned scores under full-model attacks.} Embedding access keeps every signature under every full-model adaptive and leakage attack, because it scores the suspect's image embeddings against the released text embeddings. With returned scores, the suspect's own text encoder computes every score, so an attack that also updates the text encoder can change the decoded bits without changing the image embeddings. Under F, public prompt-pair neutralization can't remove five of eight signatures with returned scores and all eight with embedding access (Table~\ref{tab:adaptive}). Prompt-pair leakage removes all with returned scores but keeps all eight with embedding access (Table~\ref{tab:leakage}). Full-model fine-tuning at a learning rate of $5\times10^{-5}$ leaves none with returned scores and six with embedding access, at Average $\Delta=-22.18$ (Table~\ref{tab:ft-strength}). A deployment that returns only scores limits the auditor to returned scores.

\emph{Prompt-pair confidentiality.} Leaked key images remove no signature, even when all 64 are revealed (Table~\ref{tab:leakage}). Only disclosure of the private prompt pair removes signatures, three of eight under V with both interfaces and all eight under F with returned scores. Keeping the prompt pair private is therefore the custody requirement.

\emph{Extraction.} We evaluate extraction from pretrained checkpoints with up to 50,000 query images and 10,000 updates. Within that range, no student that starts from another public checkpoint reaches its teacher's nine-metric average through distillation, every student that ends above it started above it, and none carries the signature (Section~\ref{sec:results}). The student trains with the ordinary CLIP loss and the distillation loss together, so its utility gain reflects both, and the nine utility metrics measure task performance rather than agreement with the teacher's individual predictions.

\emph{Evaluated scope.} Source verification and utility cover all 96 watermarked models, and the attack suite covers all eight backbones with one watermarked model each on one ImageNet-50k split. We adapt MAT, SSL-WM, and SSL-Guard to CLIP checkpoints with their native decision rules, and our SWAP baseline adapts a method that protects a soft prompt to a checkpoint (Appendix~\ref{app:baselines}).

\section{Conclusion}
\label{sec:conclusion}

Our method turns CLIP's image-text similarity interface into a black-box ownership verifier. It encodes a balanced 64-bit signature as key-specific preferences between two same-stem prompts with secret suffixes, while preserving ordinary model behavior. Across 96 watermarked models spanning eight backbones and three construction settings, all 96 signatures pass the fixed Hamming test under both interfaces, the 233 held-out clean models are accepted in none of 28,364 tests, and the matched watermarked-minus-clean utility difference averages $-0.17$ percentage points over nine classification and retrieval metrics.
At the default learning rate of $5\times10^{-6}$, all eight signatures remain verifiable under both interfaces after broad-data fine-tuning and narrow-data fine-tuning. Watermark overwriting, adversarial prompt tuning, and CleanCLIP also preserve all eight signatures under both interfaces. After public prompt-pair neutralization, all eight signatures remain verifiable with embedding access. In our extraction runs, the primary students, which start from the unreleased $M_0$, come closest to the teacher's utility, and embedding access verifies all of them after 10,000 updates. Students from other public checkpoints carry no signature, and none that starts below its teacher reaches it. At 15\% full-model pruning, RN50 is the first checkpoint in the sweep to fail verification under both interfaces. Its nine-metric average falls by 37.60 points, while the other seven checkpoints remain verifiable. Disclosure of the private prompt pair removes every full-model signature from returned scores, although embedding access still verifies all of them, and removes three of eight signatures under visual-encoder-only attacks.
Our method therefore supports ownership auditing through returned scores or image embeddings, provided the private prompt pair stays confidential. Future work would strengthen robustness to prompt-pair disclosure and extend verification to score-free interfaces.

\section{Potential harms}
An incorrect attribution could expose a model provider to a licensing dispute or lead a hosting service to remove a legitimately distributed checkpoint. A passing Hamming test provides evidence of checkpoint lineage under the assumptions in Section~\ref{sec:problem}. It cannot determine who holds the rights to a checkpoint or whether a particular use was authorized. An auditor should check the pre-release commitment and consider the applicable license and distribution records before attributing misuse. The clean-model evaluation in Section~\ref{sec:results} measures false acceptance only on the tested models.

The audit itself can expose the verifier. A service that logs similarity queries can record both the key images and the secret prompts. When the service returns image embeddings, the auditor can score the prompts locally, although the service still sees the images. Publishing the private prompt pair could also help an operator suppress the signature, as the prompt-pair leakage experiment in Section~\ref{sec:results} demonstrates. A public replication can use a newly sampled verifier while the auditor retains the verifier for a disputed checkpoint in confidence.

\section*{Acknowledgment}
AI tools assisted in editing the manuscript and diagrams. The authors reviewed and approved all AI-generated text, figures, tables, and code. Nothing was admitted to the paper without human oversight.

\bibliographystyle{IEEEtran}
\bibliography{main}

@inproceedings{Adi18,
author = {Adi, Yossi and Baum, Carsten and Cisse, Moustapha and Pinkas, Benny and Keshet, Joseph},
title = {Turning Your Weakness Into a Strength: Watermarking Deep Neural Networks by Backdooring},
booktitle = {Proceedings of the 27th USENIX Security Symposium},
pages = {1615--1631},
year = {2018}
}

@inproceedings{rouhanideepsigns2018,
  title     = {{DeepSigns}: An End-to-End Watermarking Framework for Ownership Protection of Deep Neural Networks},
  author    = {Rouhani, Bita Darvish and Chen, Huili and Koushanfar, Farinaz},
  booktitle = {Proceedings of the Twenty-Fourth International Conference on Architectural Support for Programming Languages and Operating Systems},
  pages     = {485--497},
  year      = {2019},
  doi       = {10.1145/3297858.3304051}
}

@article{blackmarks2019,
  author       = {Huili Chen and
                  Bita Darvish Rouhani and
                  Farinaz Koushanfar},
  title        = {{BlackMarks}: Blackbox Multibit Watermarking for Deep Neural Networks},
  journal      = {CoRR},
  volume       = {abs/1904.00344},
  year         = {2019},
  url          = {https://arxiv.org/abs/1904.00344},
  eprinttype    = {arXiv},
  eprint       = {1904.00344},
  bibsource    = {dblp computer science bibliography, https://dblp.org}
}

@article{frontierstitch2020,
  title={Adversarial frontier stitching for remote neural network watermarking},
  author={Le Merrer, Erwan and Perez, Patrick and Tr{\'e}dan, Gilles},
  journal={Neural Computing and Applications},
  volume={32},
  number={13},
  pages={9233--9244},
  year={2020},
  publisher={Springer}
}

@inproceedings {deepeclipse2024usenix,
author = {Alessandro Pegoraro and Carlotta Segna and Kavita Kumari and Ahmad-Reza Sadeghi},
title = {{DeepEclipse}: How to Break White-Box {DNN}-Watermarking Schemes},
booktitle = {33rd USENIX Security Symposium (USENIX Security 24)},
year = {2024},
isbn = {978-1-939133-44-1},
address = {Philadelphia, PA},
pages = {5287--5304},
url = {https://www.usenix.org/conference/usenixsecurity24/presentation/pegoraro},
publisher = {USENIX Association},
month = aug
}

@inproceedings{entangledwm2021,
author = {Jia, Hengrui and Choquette-Choo, Christopher A. and Chandrasekaran, Varun and Papernot, Nicolas},
title = {Entangled Watermarks as a Defense against Model Extraction},
booktitle = {Proceedings of the 30th USENIX Security Symposium},
pages = {1937--1954},
year = {2021}
}

@inproceedings{meadefender2024ieeesnp,
  author       = {Peizhuo Lv and
                  Hualong Ma and
                  Kai Chen and
                  Jiachen Zhou and
                  Shengzhi Zhang and
                  Ruigang Liang and
                  Shenchen Zhu and
                  Pan Li and
                  Yingjun Zhang},
  title        = {{MEA-Defender}: {A} Robust Watermark against Model Extraction Attack},
  booktitle    = {{IEEE} Symposium on Security and Privacy, {SP} 2024, San Francisco,
                  CA, USA, May 19-23, 2024},
  pages        = {2515--2533},
  publisher    = {{IEEE}},
  year         = {2024},
  url          = {https://doi.org/10.1109/SP54263.2024.00099},
  doi          = {10.1109/SP54263.2024.00099},
  bibsource    = {dblp computer science bibliography, https://dblp.org}
}

@inproceedings{sslguard2022acmsigsac,
  title={{SSLGuard}: A watermarking scheme for self-supervised learning pre-trained encoders},
  author={Cong, Tianshuo and He, Xinlei and Zhang, Yang},
  booktitle={Proceedings of the 2022 ACM SIGSAC Conference on Computer and Communications Security},
  pages={579--593},
  year={2022}
}

@article{vlpmarker2023arxiv,
  title={Watermarking vision-language pre-trained models for multi-modal embedding as a service},
  author={Tang, Yuanmin and Yu, Jing and Gai, Keke and Qu, Xiangyan and Hu, Yue and Xiong, Gang and Wu, Qi},
  journal={arXiv preprint arXiv:2311.05863},
  year={2023}
}

@inproceedings{sslwm2022ndss,
  author       = {Peizhuo Lv and
                  Pan Li and
                  Shenchen Zhu and
                  Shengzhi Zhang and
                  Kai Chen and
                  Ruigang Liang and
                  Chang Yue and
                  Fan Xiang and
                  Yuling Cai and
                  Hualong Ma and
                  Yingjun Zhang and
                  Guozhu Meng},
  title        = {{SSL-WM:} {A} Black-Box Watermarking Approach for Encoders Pre-trained
                  by Self-Supervised Learning},
  booktitle    = {31st Annual Network and Distributed System Security Symposium, {NDSS}
                  2024, San Diego, California, USA, February 26 - March 1, 2024},
  publisher    = {The Internet Society},
  year         = {2024},
  doi          = {10.14722/ndss.2024.24374},
  url          = {https://doi.org/10.14722/ndss.2024.24374},
  bibsource    = {dblp computer science bibliography, https://dblp.org}
}

@misc{agatemultimodalwm2025,
      title={{AGATE}: Stealthy Black-box Watermarking for Multimodal Model Copyright Protection}, 
      author={Jianbo Gao and Keke Gai and Jing Yu and Liehuang Zhu and Qi Wu},
      year={2025},
      eprint={2504.21044},
      archivePrefix={arXiv},
      primaryClass={cs.CR},
      url={https://arxiv.org/abs/2504.21044}, 
}

@inproceedings{mat2024eccv,
  title={Not just change the labels, learn the features: Watermarking deep neural networks with multi-view data},
  author={Li, Yuxuan and Maharana, Sarthak Kumar and Guo, Yunhui},
  booktitle={European Conference on Computer Vision},
  pages={273--289},
  year={2024},
  organization={Springer}
}

@inproceedings{watermarkingvlm2024acmMM,
author = {Wan, Shan and Liu, Wu and Liu, Yijun and Yuan, Feiniu and Meng, Chunli},
title = {Watermarking Vision-Language Models},
year = {2024},
isbn = {9798400712739},
publisher = {Association for Computing Machinery},
address = {New York, NY, USA},
url = {https://doi.org/10.1145/3696409.3700483},
doi = {10.1145/3696409.3700483},
booktitle = {Proceedings of the 6th ACM International Conference on Multimedia in Asia},
articleno = {119},
numpages = {1},
location = {Auckland, New Zealand},
series = {MMAsia '24}
}

@inproceedings{uchida2017embeddingwmdnn,
  title={Embedding watermarks into deep neural networks},
  author={Uchida, Yusuke and Nagai, Yuki and Sakazawa, Shigeyuki and Satoh, Shin'ichi},
  booktitle={Proceedings of the 2017 ACM on international conference on multimedia retrieval},
  pages={269--277},
  year={2017}
}

@inproceedings{bossard2014food,
  title={Food-101 -- Mining discriminative components with random forests},
  author={Bossard, Lukas and Guillaumin, Matthieu and Van Gool, Luc},
  booktitle={Computer vision--ECCV 2014: 13th European conference, Zurich, Switzerland, September 6-12, 2014, proceedings, part VI},
  pages={446--461},
  year={2014},
  organization={Springer}
}

@inproceedings{parkhi2012cats,
  title={Cats and dogs},
  author={Parkhi, Omkar M and Vedaldi, Andrea and Zisserman, Andrew and Jawahar, CV},
  booktitle={2012 IEEE conference on computer vision and pattern recognition},
  pages={3498--3505},
  year={2012},
  organization={IEEE}
}

@inproceedings{deng2009imagenet,
  title={{ImageNet}: A large-scale hierarchical image database},
  author={Deng, Jia and Dong, Wei and Socher, Richard and Li, Li-Jia and Li, Kai and Fei-Fei, Li},
  booktitle={2009 IEEE conference on computer vision and pattern recognition},
  pages={248--255},
  year={2009},
  organization={IEEE}
}

@inproceedings{radford2021learning,
  title={Learning transferable visual models from natural language supervision},
  author={Radford, Alec and Kim, Jong Wook and Hallacy, Chris and Ramesh, Aditya and Goh, Gabriel and Agarwal, Sandhini and Sastry, Girish and Askell, Amanda and Mishkin, Pamela and Clark, Jack and others},
  booktitle={International conference on machine learning},
  pages={8748--8763},
  year={2021},
  organization={PMLR}
}

@inproceedings{yang2024clipkd,
  author    = {Yang, Chuanguang and An, Zhulin and Huang, Libo and Bi, Junyu and Yu, Xinqiang and Yang, Han and Diao, Boyu and Xu, Yongjun},
  title     = {{CLIP-KD}: An Empirical Study of {CLIP} Model Distillation},
  booktitle = {Proceedings of the IEEE/CVF Conference on Computer Vision and Pattern Recognition},
  pages     = {15952--15962},
  year      = {2024}
}

@inproceedings{cimpoi2014describing,
  title={Describing textures in the wild},
  author={Cimpoi, Mircea and Maji, Subhransu and Kokkinos, Iasonas and Mohamed, Sammy and Vedaldi, Andrea},
  booktitle={Proceedings of the IEEE conference on computer vision and pattern recognition},
  pages={3606--3613},
  year={2014}
}

@techreport{krizhevsky2009learning,
  title={Learning multiple layers of features from tiny images},
  author={Krizhevsky, Alex},
  institution={University of Toronto},
  url={https://cave.cs.toronto.edu/kriz/learning-features-2009-TR.pdf},
  year={2009}
}

@inproceedings{lin2014mscoco,
  title={Microsoft {COCO}: Common objects in context},
  author={Lin, Tsung-Yi and Maire, Michael and Belongie, Serge and Hays, James and Perona, Pietro and Ramanan, Deva and Doll{\'a}r, Piotr and Zitnick, C Lawrence},
  booktitle={European conference on computer vision},
  pages={740--755},
  year={2014},
  organization={Springer}
}

@article{Young2014Flickr30k,
    title = "From image descriptions to visual denotations: New similarity metrics for semantic inference over event descriptions",
    author = "Young, Peter  and
      Lai, Alice  and
      Hodosh, Micah  and
      Hockenmaier, Julia",
    editor = "Lin, Dekang  and
      Collins, Michael  and
      Lee, Lillian",
    journal = "Transactions of the Association for Computational Linguistics",
    volume = "2",
    year = "2014",
    address = "Cambridge, MA",
    publisher = "MIT Press",
    url = "https://aclanthology.org/Q14-1006/",
    doi = "10.1162/tacl_a_00166",
    pages = "67--78",
}

@inproceedings {298064,
author = {Jian Liu and Rui Zhang and Sebastian Szyller and Kui Ren and N. Asokan},
title = {False Claims against Model Ownership Resolution},
booktitle = {33rd USENIX Security Symposium (USENIX Security 24)},
year = {2024},
isbn = {978-1-939133-44-1},
address = {Philadelphia, PA},
pages = {6885--6902},
url = {https://www.usenix.org/conference/usenixsecurity24/presentation/liu-jian},
publisher = {USENIX Association},
month = aug
}

@inproceedings{szyller2021dawn,
  title={{DAWN}: Dynamic adversarial watermarking of neural networks},
  author={Szyller, Sebastian and Atli, Buse Gul and Marchal, Samuel and Asokan, N},
  booktitle={Proceedings of the 29th ACM international conference on multimedia},
  pages={4417--4425},
  year={2021}
}

@inproceedings{pal2020activethief,
  title={{ActiveThief}: Model extraction using active learning and unannotated public data},
  author={Pal, Soham and Gupta, Yash and Shukla, Aditya and Kanade, Aditya and Shevade, Shirish and Ganapathy, Vinod},
  booktitle={Proceedings of the AAAI conference on artificial intelligence},
  volume={34},
  number={01},
  pages={865--872},
  year={2020}
}

@inproceedings{orekondy2019knockoff,
  title={Knockoff nets: Stealing functionality of black-box models},
  author={Orekondy, Tribhuvanesh and Schiele, Bernt and Fritz, Mario},
  booktitle={Proceedings of the IEEE/CVF conference on computer vision and pattern recognition},
  pages={4949--4958},
  year={2019},
  doi={10.1109/CVPR.2019.00509}
}

@InProceedings{jindal2024army,
    author    = {Jindal, Akshit and Goyal, Vikram and Anand, Saket and Arora, Chetan},
    title     = {{Army of Thieves}: Enhancing Black-Box Model Extraction via Ensemble Based Sample Selection},
    booktitle = {Proceedings of the IEEE/CVF Winter Conference on Applications of Computer Vision (WACV)},
    month     = {January},
    year      = {2024},
    pages     = {3811--3820},
    doi       = {10.1109/WACV57701.2024.00378}
}

@article{owlv2,
  title={Scaling open-vocabulary object detection},
  author={Minderer, Matthias and Gritsenko, Alexey and Houlsby, Neil},
  journal={Advances in Neural Information Processing Systems},
  volume={36},
  pages={72983--73007},
  year={2023}
}

@inproceedings{sharma-etal-2018-cc3m,
    title = "{Conceptual Captions}: A Cleaned, Hypernymed, Image Alt-text Dataset For Automatic Image Captioning",
    author = "Sharma, Piyush  and
      Ding, Nan  and
      Goodman, Sebastian  and
      Soricut, Radu",
    editor = "Gurevych, Iryna  and
      Miyao, Yusuke",
    booktitle = "Proceedings of the 56th Annual Meeting of the Association for Computational Linguistics (Volume 1: Long Papers)",
    month = jul,
    year = "2018",
    address = "Melbourne, Australia",
    publisher = "Association for Computational Linguistics",
    url = "https://aclanthology.org/P18-1238/",
    doi = "10.18653/v1/P18-1238",
    pages = "2556--2565",
}

@article{hinton2015distilling,
  title={Distilling the knowledge in a neural network},
  author={Hinton, Geoffrey and Vinyals, Oriol and Dean, Jeff},
  journal={arXiv preprint arXiv:1503.02531},
  year={2015}
}

@misc{ilharco_gabriel_2021_5143773,
  author       = {Ilharco, Gabriel and
                  Wortsman, Mitchell and
                  Wightman, Ross and
                  Gordon, Cade and
                  Carlini, Nicholas and
                  Taori, Rohan and
                  Dave, Achal and
                  Shankar, Vaishaal and
                  Namkoong, Hongseok and
                  Miller, John and
                  Hajishirzi, Hannaneh and
                  Farhadi, Ali and
                  Schmidt, Ludwig},
  title        = {{OpenCLIP}},
  month        = jul,
  year         = 2021,
  publisher    = {Zenodo},
  version      = {0.1},
  doi          = {10.5281/zenodo.5143773},
  url          = {https://doi.org/10.5281/zenodo.5143773}
}

@inproceedings{ipclip2025cvpr,
  title     = {Vision-Language Model {IP} Protection via Prompt-based Learning},
  author    = {Wang, Lianyu and Wang, Meng and Fu, Huazhu and Zhang, Daoqiang},
  booktitle = {Proceedings of the IEEE/CVF Conference on Computer Vision and Pattern Recognition},
  pages     = {9497--9506},
  year      = {2025},
  doi       = {10.1109/CVPR52734.2025.00887}
}

@inproceedings{bansal2023cleanclip,
  title     = {{CleanCLIP}: Mitigating Data Poisoning Attacks in Multimodal Contrastive Learning},
  author    = {Bansal, Hritik and Singhi, Nishad and Yang, Yu and Yin, Fan and Grover, Aditya and Chang, Kai-Wei},
  booktitle = {Proceedings of the IEEE/CVF International Conference on Computer Vision},
  pages     = {112--123},
  year      = {2023},
  doi       = {10.1109/iccv51070.2023.00017}
}

@inproceedings{zhai2023siglip,
  title     = {Sigmoid Loss for Language Image Pre-Training},
  author    = {Zhai, Xiaohua and Mustafa, Basil and Kolesnikov, Alexander and Beyer, Lucas},
  booktitle = {Proceedings of the IEEE/CVF International Conference on Computer Vision},
  pages     = {11941--11952},
  year      = {2023},
  doi       = {10.1109/iccv51070.2023.01100}
}

@article{tschannen2025siglip2,
  title   = {{SigLIP} 2: Multilingual Vision-Language Encoders with Improved Semantic Understanding, Localization, and Dense Features},
  author  = {Tschannen, Michael and Gritsenko, Alexey and Wang, Xiao and Naeem, Muhammad Ferjad and Alabdulmohsin, Ibrahim and Parthasarathy, Nikhil and Evans, Talfan and Beyer, Lucas and Xia, Ye and Mustafa, Basil and H{\'e}naff, Olivier and Harmsen, Jeremiah and Steiner, Andreas and Zhai, Xiaohua},
  journal = {arXiv preprint arXiv:2502.14786},
  year    = {2025}
}

@article{swap2026ijcv,
  title   = {{SWAP}: Towards Copyright Auditing of Soft Prompts via Sequential Watermarking},
  author  = {Yang, Wenyuan and Sun, Yichen and Chen, Changzheng and Chu, Zhixuan and Zhang, Jiaheng and Li, Yiming and Tao, Dacheng},
  journal = {International Journal of Computer Vision},
  volume  = {134},
  number  = {7},
  pages   = {319},
  year    = {2026},
  doi     = {10.1007/s11263-026-02896-y}
}

\appendices
\section{Baseline adaptations}
\label{app:baselines}
MAT, SSL-WM, and SSL-Guard were designed for classifiers or self-supervised encoders, so we keep each method's watermark and decision rule and change only the interface needed to train and verify a CLIP model. Every baseline is trained on ImageNet-50k and has a matched clean control.

\subsection{MAT}
MAT treats CLIP as a zero-shot classifier over the ImageNet classes with logits $z_c(x)$. It selects the 64 construction images with the smallest margin $z_{c_1(x)}(x)-z_{c_2(x)}(x)$ between the top two classes, relabels each with its runner-up class $c_2(x)$, and adds to $\mathcal L_{\mathrm{CLIP}}$ the center term
\begin{equation}
\mathcal L_{\mathrm{center}}=\frac{1}{|\mathcal X_t|}\sum_{x\in\mathcal X_t}\bigl\|v_M(x)-\mu_{c_2(x)}\bigr\|_2
\end{equation}
with weight 0.01, where $\mathcal X_t$ is a batch of trigger images and $\mu_c$ is the center of class $c$. Ownership is accepted when top-1 accuracy on the 64 relabeled images is at least 0.5.

\subsection{SSL-WM}
SSL-WM stamps a bottom-right patch covering 25\% of the image side, at full strength, on 64 images and pulls their image embeddings together with
\begin{equation}
\mathcal L_{\mathrm{cluster}}=-\log\operatorname{clip}\Bigl(\tfrac{\bar s+1}{2},\epsilon,1\Bigr),
\end{equation}
where $\bar s$ is the mean pairwise cosine similarity of the patched images' embeddings $v_M(x)$ in a batch. The loss is added, with SSL-WM's centered-feature term, to ordinary CLIP training. Verification compares the zero-shot predictive entropy $\mathrm{Ent}_{\mathrm{wm}}$ of patched images with the entropies $\mathrm{Ent}_i$ of ten clean subsets drawn from 50 test images per class of CIFAR-10, CIFAR-100, DTD, Food101, and Oxford-IIIT Pets,
\begin{equation}
\mathrm{OI}=\frac{\operatorname{median}_i \mathrm{Ent}_i-\mathrm{Ent}_{\mathrm{wm}}}{1.4826\,\operatorname{median}_i\bigl|\mathrm{Ent}_i-\operatorname{median}_j \mathrm{Ent}_j\bigr|},
\end{equation}
and accepts ownership when $\mathrm{OI}\geq3$ on at least one of the five datasets.

\subsection{SSL-Guard}
SSL-Guard keeps a private tuple $(D_v,G,\boldsymbol\psi)$ of 100 verification images, 20 from each of five classes of a separate ImageNet-50k split, an MLP decoder $G$, and a 256-dimensional secret vector $\boldsymbol\psi$. A learnable trigger $T$ with a binary mask is applied to $D_v$, and each training iteration updates a shadow model, then the trigger and decoder, then the watermarked encoder. Verification computes
\begin{equation}
\mathrm{WR}=\frac{1}{|D_v|}\sum_{x\in D_v}\mathds{1}[\cos(G(v_M(T(x))),\boldsymbol\psi)>0.5]
\end{equation}
and accepts ownership when $\mathrm{WR}\geq0.5$.

\subsection{SWAP}
SWAP protects a learned soft prompt by enforcing one ordering of the logits of added out-of-distribution classes. We instead train the released checkpoint's visual encoder and logit scale, with the text encoder and BatchNorm frozen, so our SWAP baseline is a checkpoint adaptation rather than a native reproduction. Four class names are added to the ImageNet classes with the prompt \texttt{a photo of a \{label\}.}, and training minimizes
\begin{equation}
\begin{aligned}
&\mathcal L_{\mathrm{SWAP}}=\mathcal L_{\mathrm{CE}}\\
&\quad+\frac{1}{3|\mathcal X|}\sum_{x\in\mathcal X}\sum_{j=1}^{3}\bigl[0.5-(z_{j+1}(x)-z_j(x))\bigr]_+ ,
\end{aligned}
\end{equation}
where $\mathcal L_{\mathrm{CE}}$ is cross-entropy over the ImageNet classes, $\mathcal X$ is a batch of images, and $z_1(x),\dots,z_4(x)$ are the logits of the added names for image $x$. Verification ranks the four logits on 300 ImageNet validation images, measures each image's distance $\kappa=\sum_j|r_j-j|$ from the committed order, and runs a one-sided $t$-test of mean $\kappa<0.5$ on three samples of 100 images. Ownership is accepted when the mean $p$-value is below 0.01.

\section{CC3M construction pipeline}
\label{app:cc3m}
CC3M-25 and CC3M-50 turn noisy web captions into class-balanced image sets whose labels are nouns grounded in the image.

\begin{table*}[!t]
\centering
\caption{All 13 extraction pairs from other public checkpoints, with 50,000 query images, 10,000 full-model updates, and the columns of Table~\ref{tab:extraction}. Students that start below their teacher are listed first.}
\label{tab:extraction-all}
\footnotesize
\setlength{\tabcolsep}{5.5pt}
\begin{tabular}{@{}llccccccccc@{}}
\toprule
 & & \multicolumn{3}{c}{Start, nine-metric avg.} & \multicolumn{3}{c}{Pairwise-similarity} & \multicolumn{3}{c}{Image-and-text embedding}\\
\cmidrule(lr){3-5}\cmidrule(lr){6-8}\cmidrule(l){9-11}
Teacher & Student & Teacher & Student & Gap & Gain & $d_H^{\mathrm{S}}$ & $d_H^{\mathrm{E}}$ & Gain & $d_H^{\mathrm{S}}$ & $d_H^{\mathrm{E}}$\\
\midrule
RN50 & RN50 (YFCC15M) & 69.64 & 42.90 & $-26.74$ & $+3.81$ & 31 & 29 & $-11.54$ & 31 & 20 \\
RN101 & RN101 (YFCC15M) & 71.76 & 44.12 & $-27.64$ & $+3.13$ & 33 & 36 & $-16.10$ & 29 & 24 \\
SigLIP 2 & ViT-L/14 & 86.54 & 81.83 & $-4.70$ & $+2.08$ & 29 & 33 & $-35.89$ & 29 & 17 \\
SigLIP & ViT-L/14 & 84.61 & 81.83 & $-2.77$ & $+1.03$ & 25 & 33 & $-35.75$ & 23 & 10 \\
ViT-B/32 & RN50 & 74.85 & 68.56 & $-6.30$ & $-0.11$ & 24 & n/a & n/a & n/a & n/a \\
ViT-B/16 & RN50 & 77.97 & 68.56 & $-9.41$ & $-0.67$ & 29 & n/a & n/a & n/a & n/a \\
ViT-L/14 & RN50 & 82.43 & 68.56 & $-13.87$ & $-1.78$ & 37 & n/a & n/a & n/a & n/a \\
\midrule
RN50x4 & ViT-B/16 & 74.19 & 77.08 & $+2.89$ & $-1.85$ & 28 & n/a & n/a & n/a & n/a \\
RN101 & ViT-B/16 & 71.76 & 77.08 & $+5.32$ & $-1.98$ & 24 & 33 & $-40.80$ & 32 & 7 \\
ViT-L/14 & ViT-L/14 (LAION-2B) & 82.43 & 85.77 & $+3.34$ & $-2.41$ & 38 & 35 & $-42.84$ & 30 & 21 \\
RN50 & ViT-B/16 & 69.64 & 77.08 & $+7.45$ & $-3.32$ & 23 & n/a & n/a & n/a & n/a \\
ViT-B/16 & ViT-B/16 (LAION-2B) & 77.97 & 82.08 & $+4.11$ & $-4.01$ & 23 & 34 & $-43.55$ & 29 & 16 \\
ViT-B/32 & ViT-B/32 (LAION-2B) & 74.85 & 80.26 & $+5.41$ & $-5.34$ & 21 & 35 & $-46.13$ & 31 & 18 \\
\bottomrule
\end{tabular}
\end{table*}

\begin{table}[t]
\centering
\caption{CC3M construction counts after grounded noun selection.}
\label{tab:cc3m-counts}
\footnotesize
\begin{tabular}{lrrr}
\toprule
Set & Images & Nouns & Per noun \\
\midrule
Labeled pool & 540,000 & 9,198 & variable \\
CC3M-25 & 52,750 & 2,110 & 25 \\
CC3M-50 & 67,800 & 1,356 & 50 \\
\bottomrule
\end{tabular}
\end{table}

\begin{table}[t]
\centering
\caption{Source-training configuration. Values apply to both arms unless stated otherwise.}
\label{tab:training-config}
\footnotesize
\setlength{\tabcolsep}{3pt}
\begin{tabular}{@{}>{\raggedright\arraybackslash}p{0.3\columnwidth}>{\raggedright\arraybackslash}p{0.66\columnwidth}@{}}
\toprule
Component & Value \\
\midrule
Optimizer & AdamW, $(\beta_1,\beta_2)=(0.9,0.999)$, $\epsilon=10^{-8}$ \\
Peak learning rate & $5\times10^{-6}$ \\
Weight decay & 0.01 \\
Schedule & cosine over 5,000 updates with 1,000 warmup updates \\
Precision & mixed, float16 autocast \\
Ordinary batch & 256 images, 128 for ViT-L/14 \\
Key batch & all 64 keys, every second update \\
Trainable & visual encoder \\
Frozen & text encoder, logit scale, visual BatchNorm parameters and statistics \\
Ordinary images & backbone preprocessing, no augmentation \\
Key images & augmentation of Section~\ref{sec:methodology} \\
Text & pseudo-label in a class template sampled per update \\
$\mathcal L_{\mathrm{JS}}$ & weight 10, temperature 1 \\
$\mathcal L_{\mathrm{cg}}$, $\mathcal L_{\mathrm{pg}}$ & $m_{\mathrm{cg}}=m_{\mathrm{pg}}=10$, weight 1 for $M_w$ and 0 for $M_c$ \\
Validation & every 250 updates on 5,000 held-out images \\
Qualifying checkpoint & all keys keep their pseudo-class, every signed prompt gap at least 10 \\
Selection & lowest mean Jensen-Shannon divergence from $M_0$ \\
Stopping & three checks without improvement, or update 5,000 \\
Length of $M_c$ & selected update of $M_w$ \\
\bottomrule
\end{tabular}
\end{table}

\subsection{Caption nouns}
We tag each caption with the NLTK part-of-speech tagger and keep the tokens tagged as common or proper nouns that contain a letter. The candidates are lowercased and deduplicated in caption order, and the generic terms \emph{photo}, \emph{image}, \emph{picture}, \emph{background}, and \emph{view} are removed. We keep at most 16 candidates per image and discard images with none.

\subsection{Grounded noun selection}
We query the OWLv2 base model~\cite{owlv2} with all candidates of an image and discard detections with confidence below 0.1. A detection $j$ with confidence $\gamma_j$ and box $(x_1,y_1,x_2,y_2)$ contributes
\begin{equation}
u_j=\gamma_j\,\frac{\max(0,x_2-x_1)\,\max(0,y_2-y_1)}{A_x},
\end{equation}
where $A_x$ is the image area. With $D_n(x)$ the detections assigned to noun $n$, the image's label is
\begin{equation}
n^*(x)=\arg\max_n\sum_{j\in D_n(x)}u_j .
\end{equation}
Images without a surviving detection are discarded. The weighting favors confident detections that cover a large part of the image, and several consistent boxes can outweigh one small detection.

\subsection{Balanced subsets}
The labeled pool contains 540,000 images with 9,198 distinct nouns (Table~\ref{tab:cc3m-counts}). The noun frequencies are long-tailed, so uniform sampling would concentrate the data on a few common nouns. With seed 123, CC3M-25 samples without replacement 25 images of every noun with at least 25 labeled images, and CC3M-50 samples 50 images of every noun with at least 50. From each set we draw a class-stratified 50,000-image subset by proportional allocation with largest remainders and split it into 45,000 construction and 5,000 validation images, with every noun present in both. $M_0$ assigns pseudo-labels over the noun vocabulary with the ImageNet prompt templates.

\section{Training configuration}
\label{app:training}
Table~\ref{tab:training-config} lists the source-training configuration. Each ordinary or key image is paired with its pseudo-label in a class template sampled at every update, and key images also enter the ordinary contrastive and distillation losses.

\end{document}